\documentclass[pdflatex,sn-mathphys-num]{sn-jnl}% Math and Physical Sciences Numbered Reference Style
\usepackage{graphicx}%
\usepackage{multirow}%
\usepackage{amsmath,amssymb,amsfonts}%
\usepackage{amsthm}%
\usepackage{mathrsfs}%
\usepackage[title]{appendix}%
\usepackage{xcolor}%
\usepackage{textcomp}%
\usepackage{manyfoot}%
\usepackage{booktabs}%
\usepackage{algorithm}%
\usepackage{algorithmicx}%
\usepackage{algpseudocode}%
\usepackage{listings}%
\usepackage{bm}% bold math
\usepackage{siunitx}

\usepackage{xcolor}
\usepackage{soul}

\theoremstyle{thmstyleone}%
\theoremstyle{thmstyletwo}%

\theoremstyle{thmstylethree}%

\begin{document}

\title{High-speed volumetric measurement in transparent soft solids with application to fracture}
%% highspeed mechanical characterization in 3D transparent soft solids 


\author[1]{\fnm{Xinyue} \sur{Wei}}
% \email{iauthor@gmail.com}

\author[1]{\fnm{Chenzhuo} \sur{Li}}
% \email{iiauthor@gmail.com}

\author[1,2]{\fnm{John M.} \sur{Kolinski}}
% \email{iiiauthor@gmail.com}
\equalcont{Corresponding author: john.kolinski@univ-amu.fr}

\affil[1]{%
 Institute of Mechanical Engineering, School of Engineering, École Polytechnique Fédérale de Lausanne (EPFL), 1015 Lausanne, Switzerland
}%

\affil[2]{\orgdiv{IUSTI Laboratory}, \orgname{Aix-Marseille Université}, \orgaddress{\street{Rue Enrico Fermi 5}, \city{Marseille}, \postcode{13013},  \country{France}}}

% \affil[2]{\orgdiv{Department}, \orgname{Organization}, \orgaddress{\street{Street}, \city{City}, \postcode{10587}, \state{State}, \country{Country}}}

% \affil[3]{\orgdiv{Department}, \orgname{Organization}, \orgaddress{\street{Street}, \city{City}, \postcode{610101}, \state{State}, \country{Country}}}


\abstract{
\textbf{Background} Rapidly evolving 3D processes in soft materials cannot be fully resolved by conventional imaging methods, creating a need for a measurement platform that combines volumetric imaging with high temporal resolution. This challenge is particularly acute in fracture, where the mechanical response evolves during propagation. \textbf{Objective} We aim to design and validate an integrated platform for high-speed volumetric measurement of transparent soft solids. \textbf{Methods} Scanning light-sheet microscopy and controlled mechanical loading are combined to acquire in-situ, high-speed volumetric image stacks of transparent soft samples. The material is fluorescently dyed to visualize the surface geometry, while light scattered from embedded tracer particles is used to track bulk deformation. Particle trajectories facilitate reconstruction of the displacement fields as the basis for kinematic and dynamic quantities using a constitutive response. Translation experiments and uniaxial tensile benchmarks validate the method. \textbf{Results} Benchmark translation experiments validate the particle tracking workflow by comparing prescribed rigid-body displacements with recovered particle motion and deformation gradients. Mechanical benchmark tests further verify the force and displacement measurements under uniaxial tensile loading. The platform is then used in fracture experiments, wherein the evolving crack surface and the surrounding three-dimensional displacement, deformation, and strain energy density fields are resolved during crack propagation. \textbf{Conclusions} An integrated platform for high-speed volumetric mechanical field measurement in transparent soft solids is presented. Volumetric imaging rates beyond conventional three-dimensional imaging methods are demonstrated. This experimental framework provides a quantitative approach for resolving coupled geometry and deformation fields in rapidly evolving soft-matter systems.
}

\maketitle

\section{Introduction}
The evolution of 3D mechanical fields over time is at the heart of myriad scientific and engineering problems. From the mechanical characterization of soft materials, where nonlinear or rate-dependent constitutive behavior is reflected in local deformation and stress fields~\cite{harding1960tensile,nie2009dynamic,hassan_polyacrylamide_2022}, to the poroelastic swelling and fluid transport, where deformation is coupled with solvent migration~\cite{cheng2016poroelasticity,li2026following} to the propagation of waves, where transient mechanical fields move through the material~\cite{catheline2004measurement,van2020propagation,nitta2021review} to the morphogenesis of biological tissues, where active growth generates complex three-dimensional internal stress and deformation~\cite{trejo_elasticity_2013, hartmann_emergence_2019, duclos_topological_2020, fei_nonuniform_2020}, to the fracture of materials, where new free surfaces and localized mechanical fields evolve simultaneously~\cite{freund,anderson}, mechanical fields can evolve rapidly in space and time. Time-resolved volumetric measurements are therefore essential for capturing these transient local processes and connecting them to the global system response.

Despite the need for rapid 3D mechanical characterization, experimental access to time-resolved 3D mechanical fields remains limited. While Surface-based optical methods, including wide-field imaging~\cite{pierron2011performances} and two-dimensional digital image correlation~\cite{lu2000deformation} can provide high temporal resolution, they do not directly resolve volumetric deformation inside the bulk material. Three-dimensional imaging techniques such as confocal microscopy and X-ray tomography can be used to obtain volumetric reconstruction, but these methods are typically slow, and impose a tradeoff between spatial and temporal resolution. In confocal microscopy, this limitation arises from sequential point scanning~\cite{pawley2006handbook}, whereas in X-ray tomography it arises from the collection of multiple projections for volume reconstruction~\cite{withers2021x}. Recent developments in light-sheet approaches offer an alternative strategy for increasingly rapid volumetric imaging in biological contexts~\cite{huisken2004optical,ahrens2013whole,chen2014lattice,stelzer2015light}. However, adapting this approach to quantitative mechanics remains challenging because it requires the integration of controlled mechanical loading, calibrated force and displacement measurements, and imaging that together facilitate the reliable reconstruction of three-dimensional deformation fields.

Fracture provides a particularly stringent test case for this measurement challenge - during crack advance, the material experiences large deformation gradients, near-tip singular fields, and rapid evolution of surface geometry and mechanical fields in 3D. Consequently, experimental approaches to study fracture rely on post-mortem surface analysis~\cite{sommer_formation_1969, tanaka_discontinuous_1998, lin_criterion_2010}, or on in-situ two-dimensional imaging to follow crack paths and dynamic instabilities~\cite{fineberg_marder_instability,rosen-levy}. Recent volumetric measurements in transparent materials have begun to extend these approaches to three dimensions\cite{kim2021measuring}, allowing reconstructions of the crack-front geometry and, in some cases, the surrounding deformation fields in quasi-static cracks~\cite{kolvin_topological_2018,wang_how_2022,steinhardt_geometric_2023,wang_dynamics_2023,wei_complexity_2024,wei2026falling}. Many fundamental questions in fracture relate to crack propagation in three dimensions, including crack front stability\cite{xu_analysis_1994, lazarus2001crack_partI, lin_criterion_2010, pons_helical_2010, leblond_theoretical_2011, lubomirsky_facet_2024}, crack front interaction with inclusions\cite{henry2024pinning, wei_complexity_2024} and crack-path selection~\cite{amestoy_leblond}. Addressing these questions requires measurements that capture crack geometry and surrounding mechanical fields volumetrically during dynamic propagation.

% These developments motivate the need for measurements that capture crack evolution and mechanical fields simultaneously and at high temporal resolution. Such capability would provide a route to investigate how three-dimensional crack fronts evolve during propagation, how competing crack segments or branches interact, how elastic energy is redistributed around evolving free surfaces, and how local mechanical fields contribute to crack-path selection.

In this work, we present an integrated platform for high-speed volumetric measurements in transparent soft solids, combining scanning light-sheet microscopy with controlled mechanical loading. The system is calibrated and benchmarked via controlled measurements of particle motion, force, and displacement, and is demonstrated in fracture as an extreme test case of rapidly evolving three-dimensional sample geometry and mechanical fields.

\section{Methods}
\subsection{Integrated high-speed volumetric measurement platform of light-sheet microscopy and mechanical testing}

\begin{figure}[h]
    \centering
    \includegraphics[width=1\linewidth]{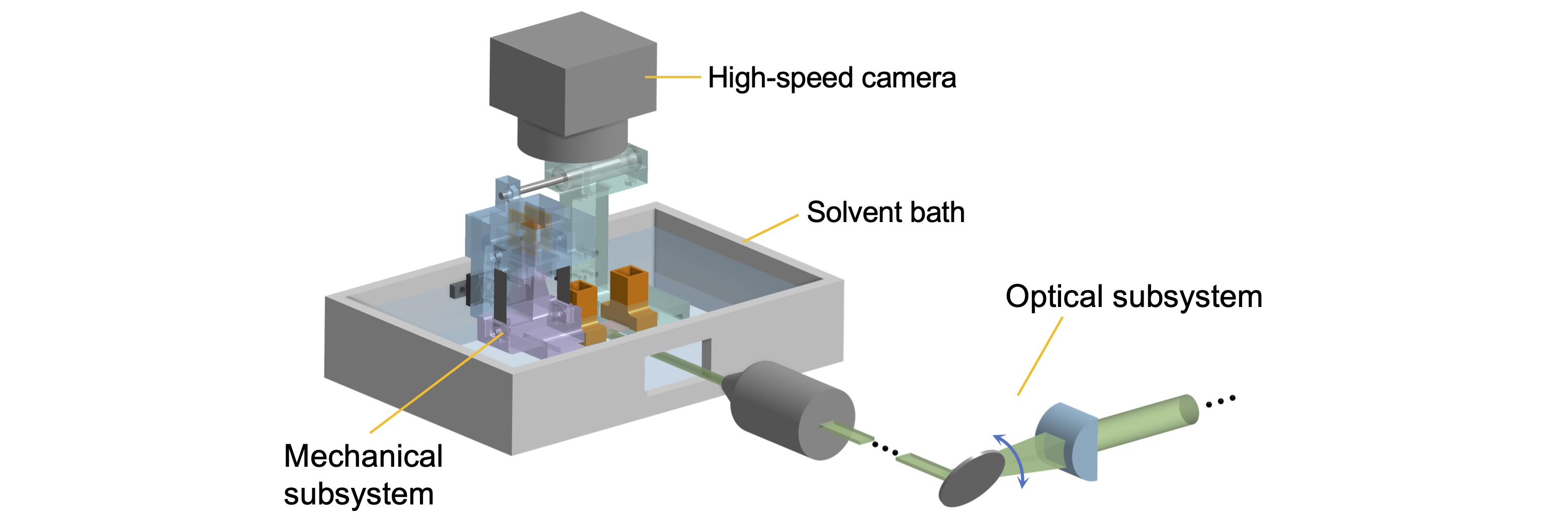}
    \caption{Schematic of the experimental platform. The integrated setup consists of mechanical and optical subsystems, detailed in Fig.~\ref{fig:mechanical_subsystem} and Fig.~\ref{fig:optical subsystem}, respectively. The sample is immersed in an index-matching solvent. 3D datasets are acquired by scanning a thin laser sheet through the sample thickness, recorded by a camera positioned normal to the imaging plane. The photographic overview of the platform is provided in Appendix~\ref{appx:photo}.}
    \label{fig:schematic setup}
\end{figure}

An integrated light-sheet microscopy and mechanical testing platform is developed to measure three-dimensional deformation fields in transparent soft solids under controlled mechanical loading. The platform combines macroscopic mechanical measurements with high-speed volumetric imaging, allowing both the far-field mechanical response and the local material kinematics to be measured simultaneously in-situ. The system consists of a mechanical and an optical subsystem, as shown in Fig.~\ref{fig:schematic setup}. The mechanical subsystem is used to apply controlled remote tensile stretch while recording the applied force and gauge length. The optical subsystem is used to scan a thin laser sheet through the sample thickness and record image sequences at high-speed onto the camera's recording sensor; these scanned images are ultimately used for the reconstruction of time-resolved volumetric datasets. The two subsystems are described in detail in Section~\ref{Section: mechanical subsystem} and Section~\ref{Section: optical subsystem}, respectively.

As a demanding test case, we apply the platform to fracture in a brittle transparent hydrogel, where crack propagation involves rapid motion, large deformation gradients, evolving 3D surfaces, and localized near-tip deformation. The material used in these experiments is a brittle polyacrylamide hydrogel containing 13.8\% w/v acrylamide monomer with 2.67\% bis-acrylamide crosslinker. This hydrogel is commonly used in studies of brittle fracture~\cite{livne_breakdown_2008,livne_near-tip_2010,goldman_boue_failing_2015,kolvin_nonlinear_2017,kolvin_topological_2018, wang_how_2022, li_crack_2023, wang_dynamics_2023, wang2023tensile, li_3d_2024, wei_complexity_2024,wei2026falling}. Rhodamine-B-labeled monomer generates contrast for the identification of the 3D crack surface geometry, and the embedded tracer particles are used to resolve the kinematic fields. To minimize optical distortion at the interfaces, the hydrogel sample is immersed in a refractive-index-matching solvent in a large bath. The sample preparation follows the protocols described in the application note~\cite{menter_acrylamide}.

\subsection{Mechanical subsystem}\label{Section: mechanical subsystem}
\begin{figure}[h]
    \centering
    \includegraphics[width=1\linewidth]{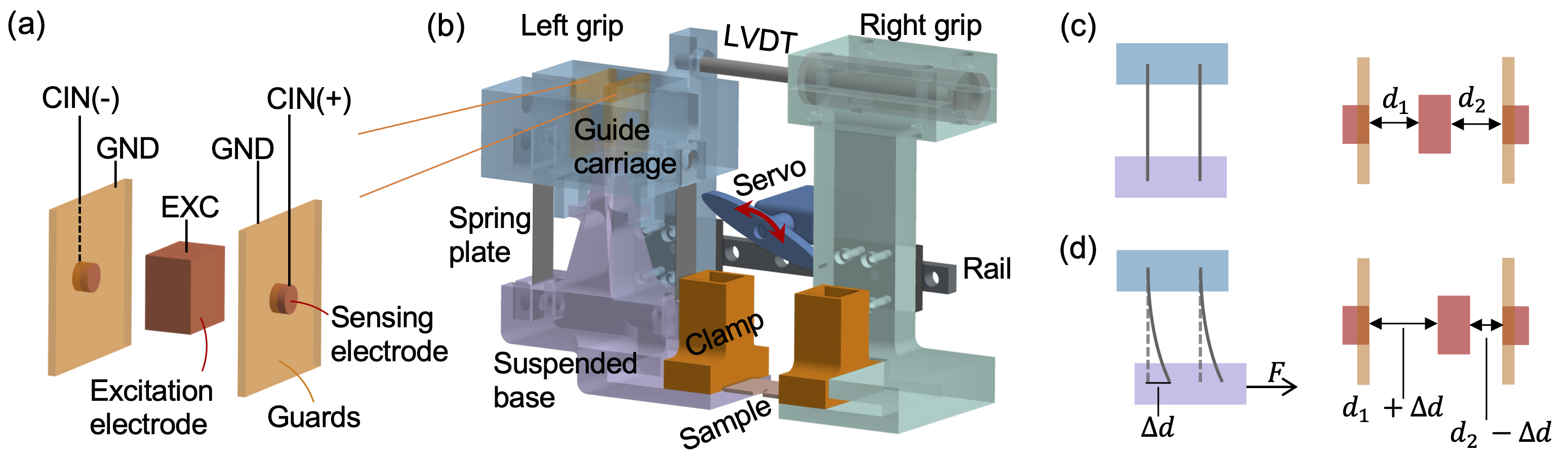}
    \caption{Illustration of the mechanical subsystem. (a) The electrodes used for force measurement are configured as follows: a central electrode is connected to the excitation output (EXC) of the AD7745/46 differential capacitance-to-digital converter, while the sensing electrodes are connected to the CIN$-$, and CIN$+$ inputs. Grounded copper guards surround the sensing electrodes to minimize noise and parasitic capacitance. The sensing electrodes and guards are attached to the upper guide carriage in (b), while the excitation electrode is attached to the suspended base. (b) The gel sample is gripped by magnetic clamps. The right grip (green) and the guide carriage of the left grip (blue) slide along a low-friction rail. Tensile loading is applied by a precision servo. The left grip consists of an upper guide carriage and a lower suspended base (purple) connected by two steel flexure plates (thickness \SI{500}{\micro m}). A linear variable differential transformer (LVDT), attached to both grips, is used to measure the gauge length. (c–d) The applied tensile force $F$ induces a deflection $\Delta d$ in the spring plates, resulting in the translation of the excitation electrode, and thereby generating a differential capacitance signal proportional to the load for small deflections as described in the text.}
    \label{fig:mechanical_subsystem}
\end{figure}

% \red{Adjustment for force offset}
The mechanical subsystem is used to apply and measure the far-field stretches, as shown in Fig.~\ref{fig:mechanical_subsystem}. Magnetic grips are used to clamp the sample to the loading stage. Remote tensile stretch is then applied to the sample via the loading stage by a precision servo actuator, which converts rotary motion into a controlled displacement. The sample gauge length is monitored using a linear variable differential transducer (LVDT) mounted between the grips. To resolve the small forces generated during the fracture of soft hydrogels, a custom high-sensitivity capacitive force sensor is used. The equivalent circuit is depicted in Fig.~\ref{fig:mechanical_subsystem}(a); the integrated installation is depicted in Fig.~\ref{fig:mechanical_subsystem} (b), and the mechanical response of the sensor is depicted schematically in the unloaded and loaded configurations Fig.~\ref{fig:mechanical_subsystem} (c) and (d), respectively. 

The capacitive force sensor utilizes a three-electrode configuration: a central excitation electrode is suspended between two fixed sensing electrodes as shown in Fig.~\ref{fig:mechanical_subsystem}(a). To ensure signal integrity and reduce noise, copper guards are employed as shields around the sensing electrodes. The suspended part is mechanically connected to two parallel steel flexure plates that allow for a linear, low-stiffness response to applied loads. As a tensile force $F$ is applied, the resulting deflection of the spring plates $\Delta d$ shifts the central electrode, altering the gap distances ($d_1 + \Delta d$ and $d_2 - \Delta d$) relative to the sensing electrodes (Fig.~\ref{fig:mechanical_subsystem}(c) \ (d)). This displacement is captured as a change in the differential capacitance, 
\begin{equation}
    \Delta C = \epsilon A \left( \frac{1}{d_1 + \Delta d} - \frac{1}{d_2 - \Delta d}\right),
\end{equation}
where $\epsilon$ is the permittivity of air, $A$ is the face area of the plates, $d_1$ and $d_2$ are the initial gaps, and $\Delta d$ is the force-induced displacement of the suspended electrode. For symmetric initial gaps ($d_1 = d_2 = d_0$) and , and small deflections ($\Delta d \ll d_0$), the differential capacitance varies linearly with $\Delta d$ as
\begin{equation}
     \Delta C \approx \frac{-2\epsilon A }{d_0^2}\Delta d. 
\end{equation}
The linear relationship is verified and calibrated in Appendix~\ref{appx: mechanical calibration}. All experiments reported here are performed within the calibrated linear regime.

\subsection{Optical subsystem}\label{Section: optical subsystem}
\begin{figure}[h!]
    \centering
    \includegraphics[width=1\linewidth]{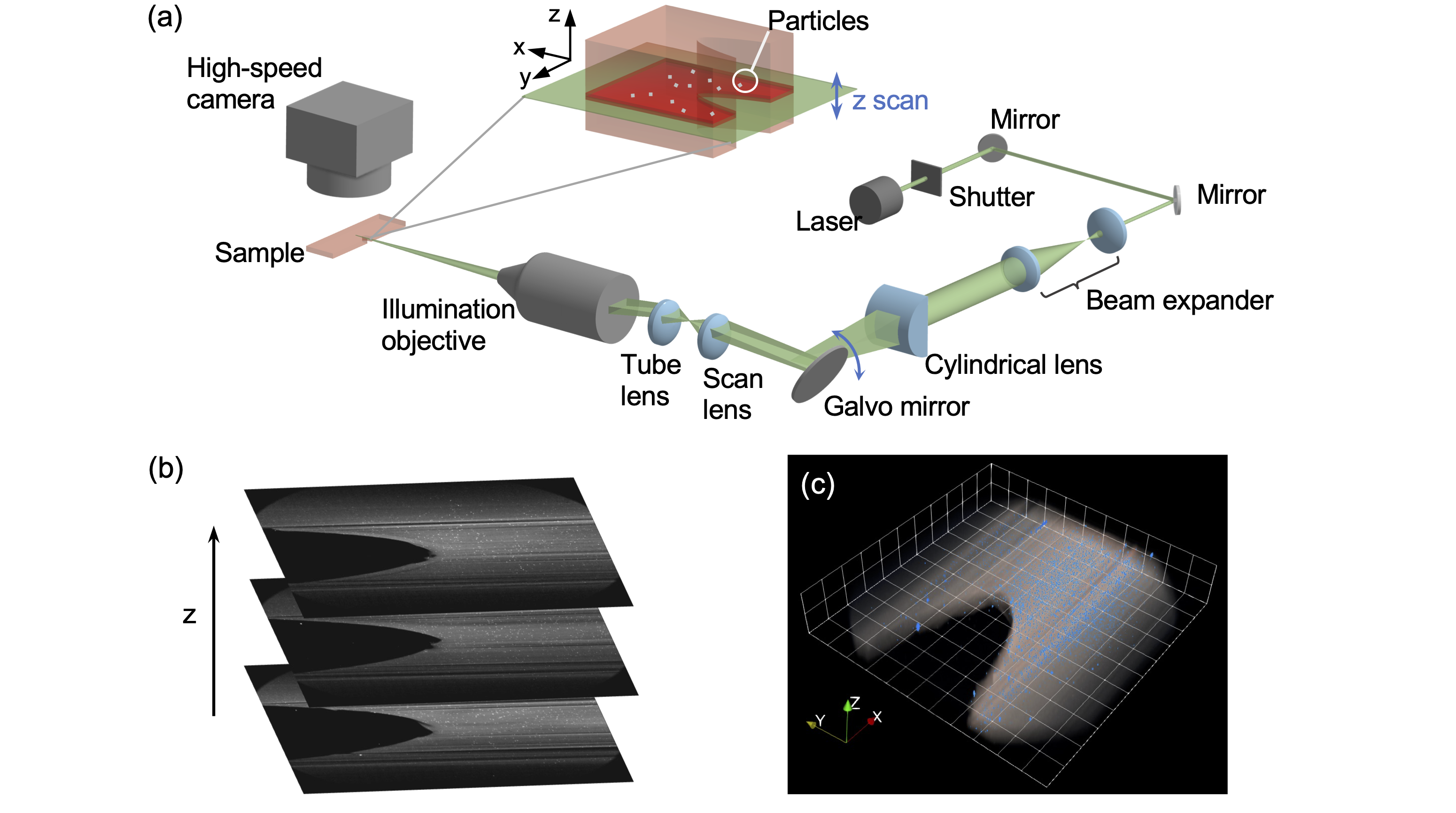}
    \caption{Optical subsystem and volumetric imaging pipeline. (a) Schematic of the scanning laser sheet setup. The laser beam (wavelength of \SI{525}{nm}) is focused into a single plane using a cylindrical lens. A galvo-driven mirror scans the resulting light sheet through the sample thickness along the sample's $z$-axis. The illumination objective and tube lens focus the scanning sheet within the specimen. A macroscope (Nikon AZ100 zooming body) focuses the emitted and scattered light onto the sensor of a high-speed camera (Photron Nova S12), placed normal to the scan plane. A manual shutter blocks the beam during data saving and parameter setup to minimize photobleaching. The beam expander increases the beam diameter to fill the back aperture of the illumination objective, allowing the full illumination $NA$ to be used. The scan lens and tube lens form a $4f$ relay that images the galvo mirror onto the back focal plane of the illumination objective, ensuring stable angular scanning of the beam without lateral beam walk. (b) Sequential 2D image stacks, depicted obliquely, are captured during a single scan cycle. The sample fluorescence generates bulk contrast, while the light scattered from the particles is significantly brighter than the fluorescent signal, facilitating intensity based segmentation. (c) The reconstructed 3D volume shows the fully resolved geometry of the crack tip and the internal distribution of particles. The grid size is \SI{200}{\micro m}
}
    \label{fig:optical subsystem}
\end{figure}

The optical subsystem enables high-speed volumetric imaging in slender, transparent soft solids, with the fracture experiment serving as a stringent demonstration case. In this application, the imaging system enables 3D imaging of both the evolving crack geometry and the 3D kinematic fields within the bulk gel around the crack tip. A schematic overview of the system is shown in Fig.~\ref{fig:optical subsystem}(a), which consists of the illumination path and the imaging system. 

The illumination path of the optical subsystem is based on the openSPIM architecture~\cite{pitrone_openspim_2013}, and follows the configuration used in previous fracture experiments~\cite{wei2026falling}. A laser beam of wavelength \SI{525}{nm} is first expanded so as to fill the back aperture of the illumination objective. The expanded beam then passes through a cylindrical lens, which focuses the light along a single axis to generate a thin light sheet. This sheet is scanned through the volume upon reflection from a high-speed, galvo-driven mirror. The galvo typically oscillates at \SI{50}{Hz}, sweeping the light sheet through the sample thickness. To ensure stable angular scanning without lateral beam walk at the objective back focal plane, the galvo mirror is relayed onto the illumination objective using a scan lens and tube lens arranged in a $4f$ configuration. Two adjustable mirrors upstream of the scan optics provide beam alignment along the optical axis. A manual shutter blocks the beam during data saving and parameter adjustment, reducing photobleaching of the fluorescent dye.

In the imaging path, fluorescence emitted from the dyed gel and light scattered from the embedded tracer particles are collected orthogonally to the illumination plane. The fluorescent and scattered signals are imaged onto a high-speed camera (Photron Nova S12) using a Nikon AZ100 zooming body equipped with a Nikon AZ Plan Fluor 2× objective. The camera records sequential 2D images as the light sheet scans through the sample. The fluorescent dye provides contrast for the gel volume and the evolving crack surface, while the tracer particles appear as bright, Gaussian regions that can be localized and linked between successive stacks. Each scan cycle thus produces a time-resolved stack of 2D image slices, as shown in Fig.~\ref{fig:optical subsystem} (b). These planar slices are then assembled into a reconstructed volumetric image; a typical example of a reconstructed volume is shown in Fig.~\ref{fig:optical subsystem} (c), where the crack tip is fully resolved together with the particles. This volumetric imaging pipeline provides the input for subsequent crack surface reconstruction, particle tracking, deformation measurement, and energy-density calculations.

\subsection{Experimental protocol and synchronization}
\begin{figure}[h]
    \centering
    \includegraphics[width=1\linewidth]{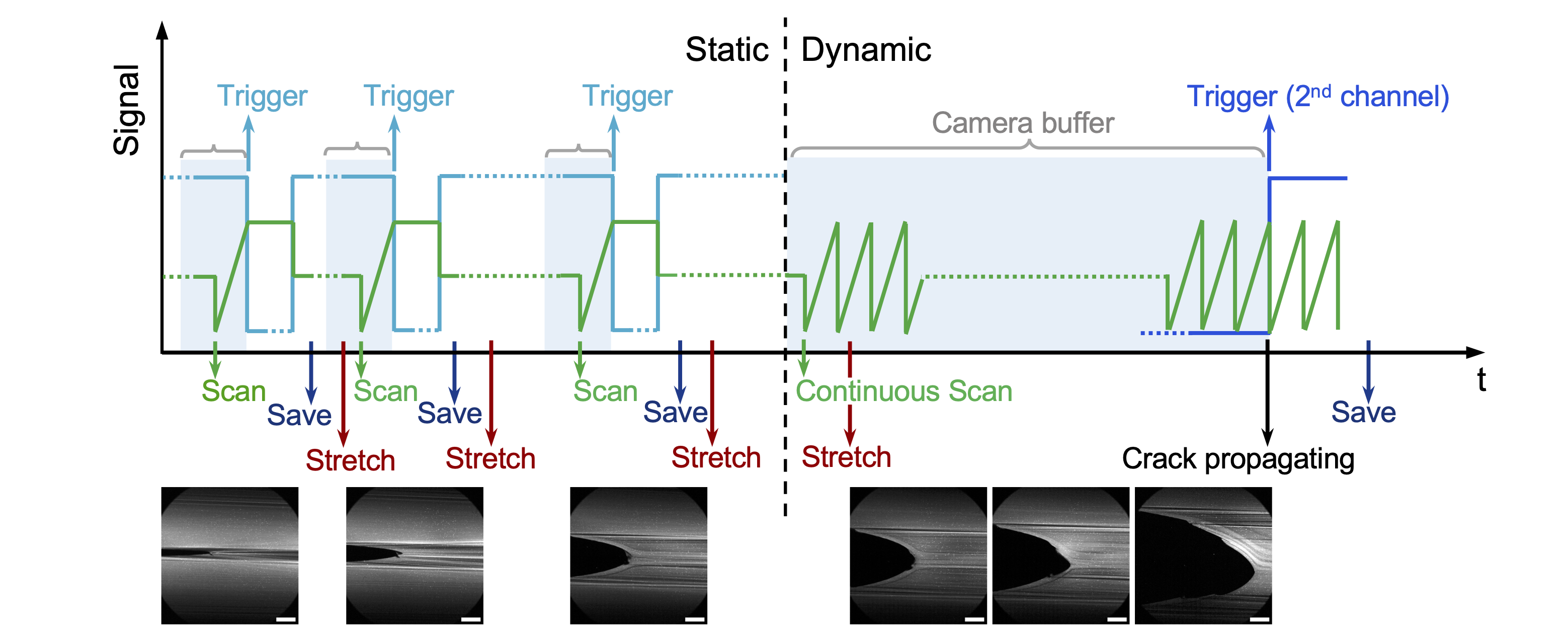}
    \caption{Timing diagram for coupled optical and mechanical data acquisition. The system operates in two modes - static, and dynamic - corresponding to quasi-static crack opening and rapid crack advance, respectively. In the quasi-static regime, volumetric imaging is performed using discrete galvo scans (green), and the high-speed camera operates in end-triggered buffer mode (blue); thus, images are continuously written into the internal memory buffer during the scan, and a hardware trigger pulse is issued immediately upon completion of the scan waveform, triggering the camera. Both signals are generated from a single waveform generator. During the pause intervals between scans, the image stack, mechanical signals from the LVDT, and capacitive force sensor are sampled and saved (dark blue), followed by the next increment of applied stretch (red). In the dynamic regime, the operator switches the system to continuous, high-speed scanning to capture the rapid evolution of the crack as it propagates. A second-channel trigger (purple) concludes the high-speed imaging once the crack advances beyond the region of interest. Representative 2D slices at different time points illustrate the crack opening and propagation. Scale bars represent \SI{300}{\micro m}.
}
    \label{fig:timing diagram}
\end{figure}

To demonstrate the spatial and temporal capability of the system, we image a crack advancing through the sample dynamically in 3D. To this end, volumetric imaging is synchronized with the mechanical loading using two distinct imaging protocols - the first for quasi-static crack opening (`Static'), and the second for rapid crack propagation (`Dynamic') (Fig.~\ref{fig:timing diagram}). The images are thus acquired using a hybrid sampling logic: in the static regime, volumes are acquired at discrete loading increments (stretch steps), whereas in the dynamic regime volumes are acquired as a strict function of time to resolve rapid crack evolution. The galvo scanning frequency of \SI{50}{Hz} and the camera acquisition rate of 4000 fps thus generate 80 $z$ slices per volumetric stack, where each slice is separated by \SI{4}{\micro m} from the next along the $z$ axis. Each reconstructed 3D volume is acquired over \SI{20}{ms}. This design allows the optical system to acquire stable, well-defined 3D stacks at prescribed far-field stretches, and to switch into continuous recording mode when the crack geometry and fields evolve rapidly, without saturating the camera's buffer.

In the static regime, the hydrogel sample is stretched incrementally by applying discrete far-field stretch steps. After each stretch increment, a single volumetric scan is initiated at a user-chosen time, typically once the mechanical response has stabilized. An NI card is used to generate both the scan waveform followed by a trigger signal to the camera. The high-speed camera operates in end-triggered buffer mode, continuously recording into its internal memory during the scan and receiving a trigger pulse at the completion of the scanning to define a single volumetric stack. During the subsequent pause window, the acquired image stack and the mechanical signals from the LVDT and capacitive force sensor are recorded, and the system is prepared for the next stretch–scan cycle. Repeating this procedure yields a sequence of volumetric datasets that can be associated with discrete far-field stretch increments.

When the fracture transitions from a quasi-static- to a rapidly-advancing crack, we switch to a dynamic acquisition mode. In this regime, the galvo is driven continuously to generate back-to-back volumetric scans without pause, and the camera records continuously until its buffer is full to resolve the crack-front evolution on rapid timescales. The operator triggers the end of the high-speed imaging sequence, and the buffer can then be read out. Representative slices in Fig.~\ref{fig:timing diagram} illustrate the qualitative change from incremental crack opening in the static regime to crack propagation in the dynamic regime.

\section{Results and discussion}
\subsection{Benchmarking the experimental platform}
Before using the platform to image propagating cracks, we validate the the particle-tracking workflow and the mechanical subsystem on two canonical configurations: rigid-body displacement and uniaxial loading. The first benchmark consists of externally prescribed three-dimensional rigid-body translation, applied with precision stages, which can be compared with the locally measured displacements from the particles; the second benchmark consists of a comparison of average force and displacement measurements from the mechanical sub-system with the local values of stretch and stress, obtained from particle tracking and the application of an independently measured constitutive characterization of the gel.

\begin{figure}[!h]
    \centering
    \includegraphics[width=1\linewidth]{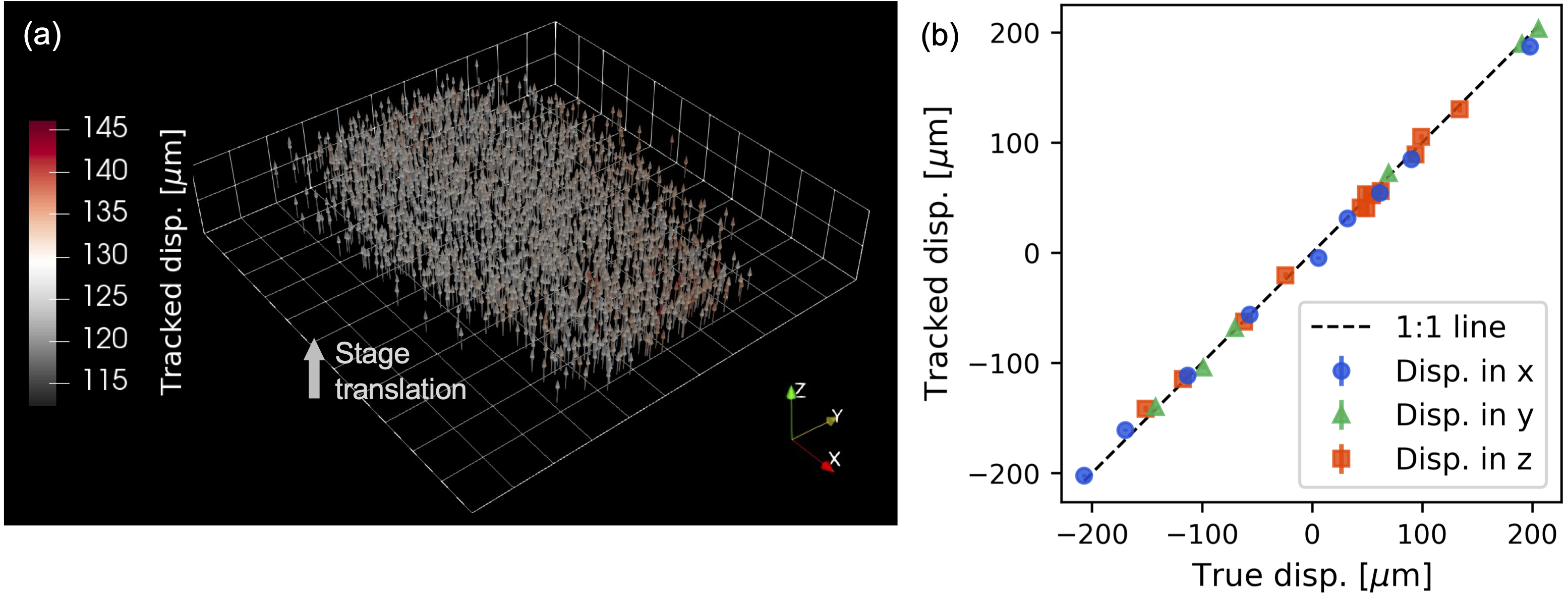}
    \caption{Particle-tracking benchmark using prescribed stage translations. (a) 
    Representative displacement vectors recovered from particle tracking during a rigid stage translation in $z$; vectors are plotted at the tracked particle positions and colored by displacement magnitude.(b) Tracked displacement along the imposed translation direction compared with the prescribed stage displacement for translations along $x$, $y$, and $z$. The dashed line is the $1:1$ line. Error bars show the standard deviation across tracked particles and are smaller than the marker size}
    \label{fig dynamic:benchmark_translation}
\end{figure}

In the first benchmark, the locally measured displacements shown in Fig.~\ref{fig dynamic:benchmark_translation}(a) agree closely with the prescribed values over the full tested range for translations along $x$, $y$, and $z$, as shown in Fig.~\ref{fig dynamic:benchmark_translation}(b), with standard deviations smaller than the marker size. This test confirms that the imaging, particle locating, and linking pipeline can reliably resolve 3D sample motion at the required displacement scale for the fracture experiments. The same dataset is used in the following section to quantify the noise floor of the local deformation-gradient calculation.

\begin{figure}[!h]
    \centering
    \includegraphics[width=1\linewidth]{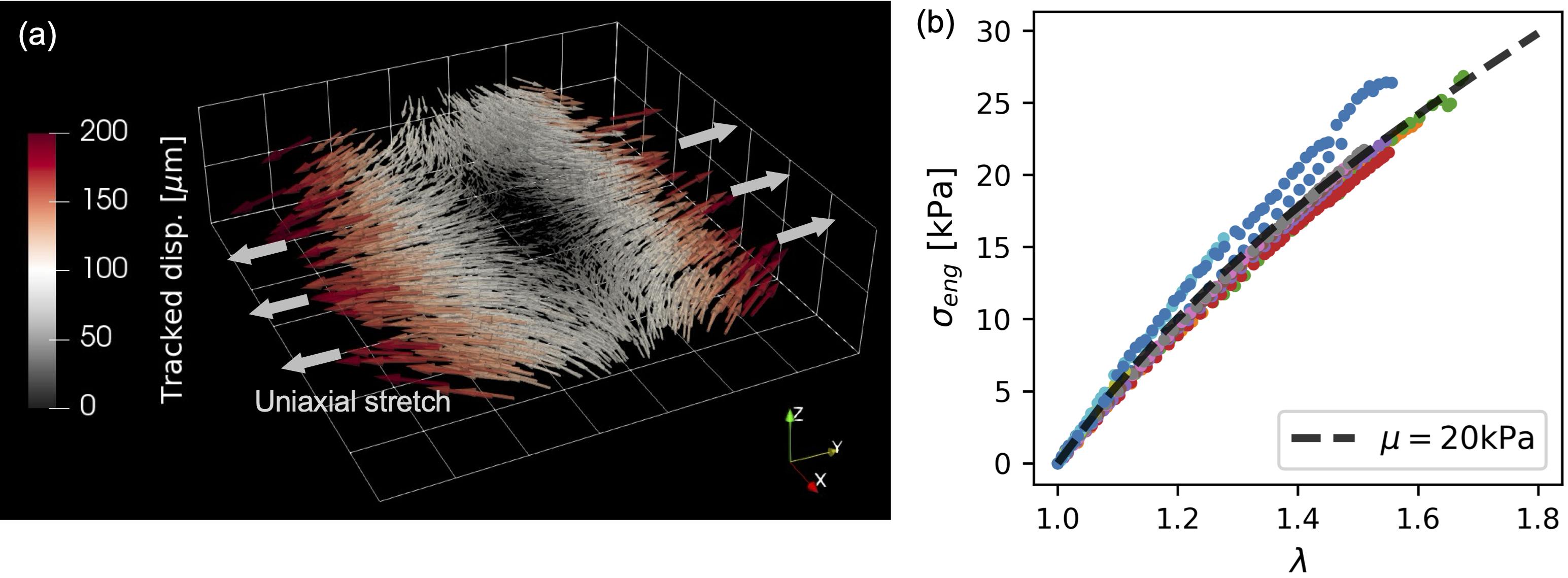}
    \caption{Mechanical benchmark under uniaxial tensile loading. (a) A representative particle displacement field measured in an uncracked hydrogel sample under uniaxial stretch; vectors are plotted at particle positions and colored by displacement magnitude, with zero displacement at the center of the sample. (b) Engineering stress-stretch response measured from 11 independent tensile tests on different samples of the same hydrogel material used for the fracture experiments. The dashed black curve shows the Neo-Hookean constitutive response, $\sigma_{\mathrm{eng}}=\mu(\lambda-1/\lambda^2)$, with the independently measured shear modulus $\mu=20~\text{kPa}$ of the gel.}
    \label{fig dyn:benchmark_uniaxial}
\end{figure}

The mechanical subsystem is benchmarked using uniaxial tensile tests on uncracked hydrogel samples. In this test, the LVDT provides the average gauge length, and therefore enables calculation of the applied stretch $\lambda$, while the calibrated capacitive force sensor provides a measurement of the tensile force $F$ used to calculate the engineering stress $\sigma_{\mathrm{eng}} = F/A$, where $A$ is the initial cross-sectional area of the sample. The displacement field measured near the center of the sample is determined locally from particle tracking measurements, as shown in Fig.~\ref{fig dyn:benchmark_uniaxial}(a). The resulting stress-stretch curves from tensile tests carried out with different samples are shown in Fig.~\ref{fig dyn:benchmark_uniaxial}(b). The experimental response is well described by the incompressible Neo-Hookean material model, with a shear modulus of $\mu=\SI{20}{kPa}$. This agreement provides a consistency check for the force and displacement calibrations described in Appendix~\ref{appx: mechanical calibration}. 

\subsection{Validation of particle tracking pipeline}
The benchmark translation experiments provide a controlled dataset for validating the particle tracking pipeline used to reconstruct local kinematic fields. In these experiments, the sample undergoes a prescribed rigid-body translation – all tracer particles should experience the same displacement and the true deformation gradient is the identity tensor, i.e. $\mathbf{F}=\mathbf{I}$. Any measured spatial variation in particle displacement, or any deviation of $\mathbf{F}$ from $\mathbf{I}$, therefore reflects the combined uncertainty of particle localization, linking, and deformation-gradient calculation. This makes the translation benchmark a direct estimate of the measurement noise floor, before the sample undergoes any deformation.

The particle-tracking pipeline consists of three primary steps: particles are first located in each three-dimensional image stack; then, particles are linked with the corresponding particle in the subsequent stacks. From the coordinates of each linked particle, the displacement fields are determined, and the local kinematic quantities are calculated from the relative displacements of neighboring particles as described elsewhere\cite{benkley_estimation_2023}. The detailed data-processing workflow and localization parameter-comparison are provided in Appendices~\ref{appx:data_process_workflow} and \ref{appx:particle_tracking}, respectively. Here, we focus on evaluating the uncertainty of the deformation-gradient calculation using the measured particle translations. 

\begin{figure}[!h]
    \centering
    \includegraphics[width=1\linewidth]{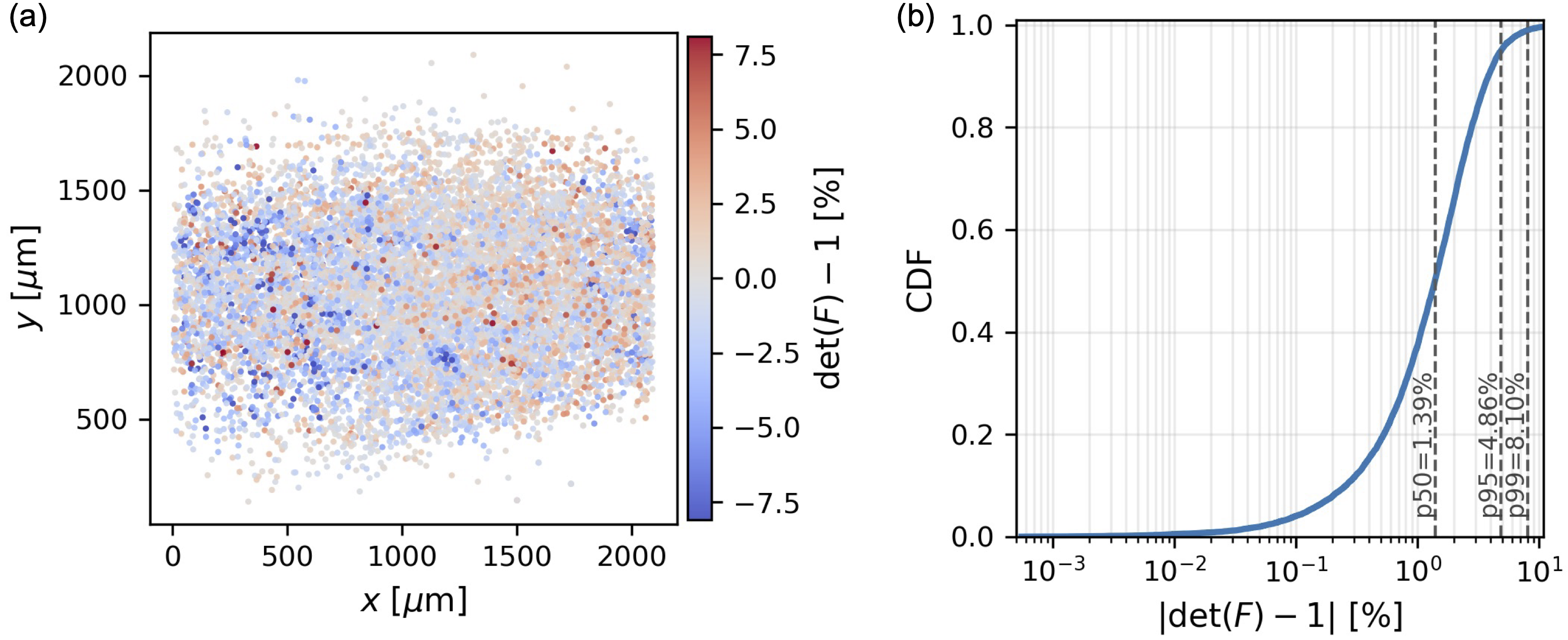}
    \caption{$\mathbf{F}$ error for a rigid-translation benchmark dataset. (a) Spatial map of the signed volume-change error, $\det(\mathbf{F})-1$, evaluated at reference tracer positions and projected onto the $xy$ plane. (b) Cumulative distribution of the absolute error $|\det(\mathbf{F})-1|$ on a logarithmic axis; dashed lines mark the median, 95th percentile, and 99th percentile values. }
    \label{fig:F_error}
\end{figure}

For each particle, the local deformation gradient tensor $\mathbf{F}$ is estimated from the relative displacement of neighboring particles as described elsewhere\cite{benkley_estimation_2023}. For the rigid body translation imposed on the sample, the expected value of $\mathbf{F}$ is $\mathbf{F}=\mathbf{I}$, and therefore $\det(\mathbf{F})=1$ everywhere. Deviations of $\det(\mathbf{F})$ from unity therefore quantify the noise of the kinematic characterization. The spatial map in Fig.~\ref{fig:F_error}(a) shows that $\det(\mathbf{F})-1$ is centered close to zero, without a strong systematic bias across the field of view, confirming the mean value expected for rigid body translation. The cumulative distribution in Fig.~\ref{fig:F_error}(b) gives a more quantitative estimate of this error: the median absolute deviation is $1.39\%$, while the 95th and 99th percentiles are $4.86\%$ and $8.10\%$, respectively. These results define the experimental noise floor for the local kinematic measurements, and provide a lower bound for the uncertainty expected when the same pipeline is applied to samples undergoing deformation.

\subsection{In-situ measurement of crack propagation}
We now apply the benchmarked particle-tracking and mechanical measurement pipeline to the study of fracture to demonstrate the rapid in-situ volumetric measurement enabled by the platform. The crack is first brought close to propagation by stepwise mechanical loading. Once the crack begins to advance spontaneously, the system records volumetric images continuously, so that both the evolving three-dimensional crack geometry and the surrounding kinematic fields are measured during propagation. .

\begin{figure}[!h]
    \centering
    \includegraphics[width=1\linewidth]{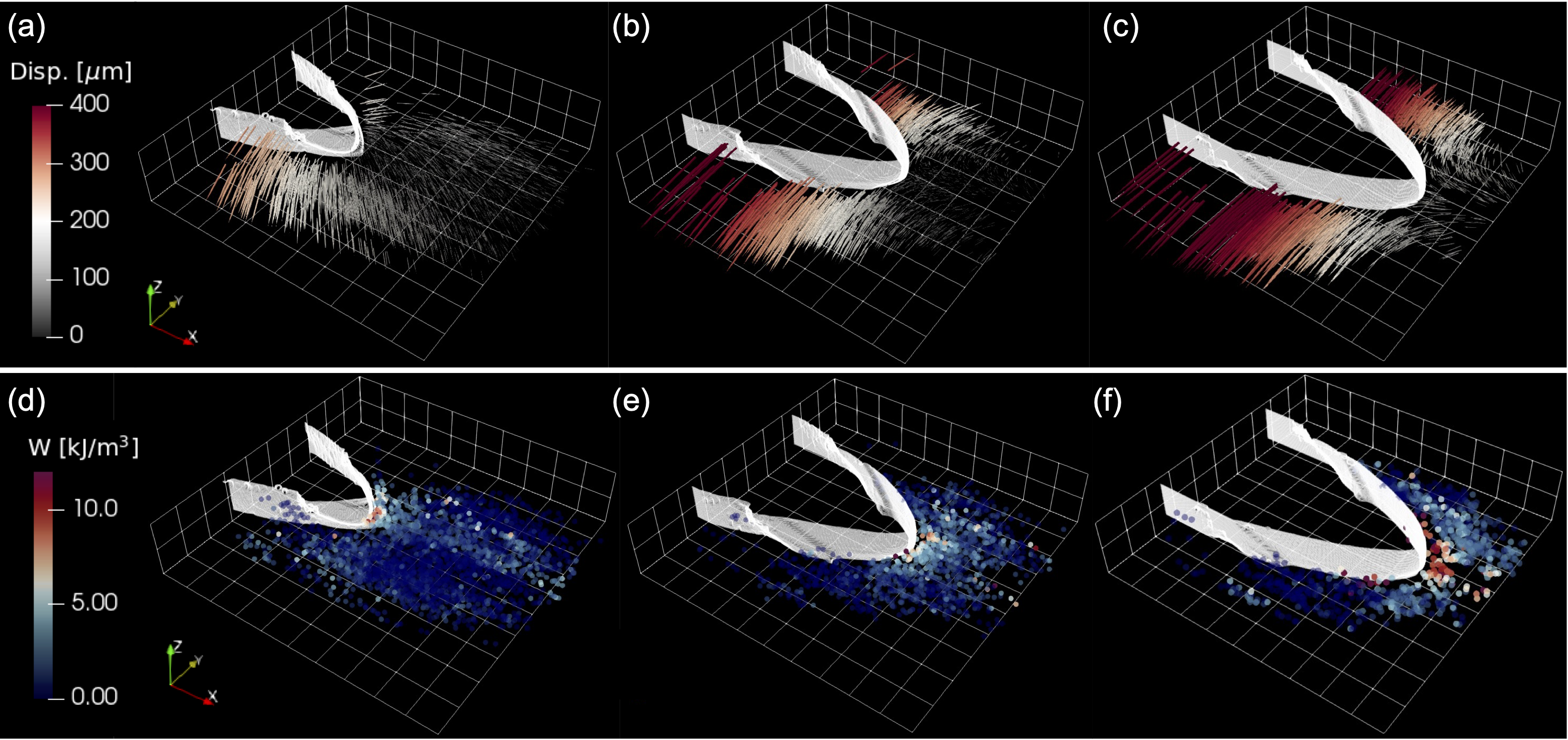}
    \caption{Representative in-situ volumetric measurement of crack surface geometry and surrounding mechanical fields during crack propagation. The white surface shows the reconstructed three-dimensional crack surface. (a-c) Displacement vectors of tracked particles, plotted in the current configuration and colored by displacement magnitude. (d-f) Strain energy density $W$ for the same three volumetric snapshots. The grid spacing is \SI{200}{\micro\meter}.}
    \label{fig:disp_W}
\end{figure}

The reconstructed crack surface and the displacement vectors of the surrounding particles are shown in the same graphs in Fig.~\ref{fig:disp_W}(a-c). As the crack propagates, the geometry of the crack surface evolves together with the surrounding displacement fields, demonstrating that the platform captures both crack-front evolution and the associated three-dimensional deformation field, in-situ.

The same volumetric snapshots are used to compute the local strain energy density $W$ derived from the measured deformation fields using an incompressible Neo-Hookean constitutive model, as shown in Fig.~\ref{fig:disp_W}(d-f). Thus, our measurements provide a quantitative mechanical field that can be analyzed together with the crack geometry. Although the data in Fig.~\ref{fig:disp_W}(a-f) are plotted in the current configuration, both the crack geometry and the kinematic fields can be mapped to the reference configuration using the particle tracking results\cite{wei2026falling}. 
% The full time-resolved measurements are provided in \red{Supplementary Movies}.

\section{Discussion and Conclusion}
In this work we present the design, calibration, and validation of an integrated platform for high-speed volumetric measurement of three-dimensional mechanical fields in slender, transparent, soft solids. By combining scanning light-sheet microscopy with mechanical loading and sensing, the system enables time-resolved three-dimensional reconstruction of crack surfaces, displacement fields, and derived mechanical quantities. We calibrated and benchmarked the platform using controlled measurements, and further demonstrated the platform's versatility using a stringent test case for volumetric experimental mechanics: a propagating crack, where evolving free surfaces, large deformation gradients, and near-tip diverging fields must be resolved simultaneously.

A key advance of this system is its ability to bridge the gap between volumetric imaging and quantitative experimental mechanics at high temporal resolution. Existing three-dimensional imaging methods often face a trade-off between field of view, acquisition rate, and mechanical quantification, particularly when deformation is fast, spatially heterogeneous, or coupled to evolving boundaries. By combining surface reconstruction, particle tracking, and mechanical sensing in a single workflow, the present approach provides direct access to displacement, deformation gradients, strain energy density, and mechanical response during dynamic processes.

% While demonstrated in the context of fracture, the methodology is broadly applicable to a wide range of problems involving fast three-dimensional deformation in transparent materials.

Beyond fracture, we anticipate that the platform may prove relevant to mechanical problems in which the governing fields are three-dimensional, transient, and inaccessible from planar measurements alone. This capability is may prove particularly useful for the study of nonlinear constitutive behaviors, transient elastic-wave propagation, and poroelastic deformation and transport, where mechanical characterization requires both volumetric access and temporal resolution. By providing in situ measurements of volumetric kinematics, the evolving surface geometry, and far-field mechanical response, this study realizes an experimental approach for studying fast, three-dimensional mechanics in transparent soft materials.

% In this work, we present the design, calibration, and validation of a high-speed volumetric imaging platform for quantitative measurement of evolving crack geometry and surrounding mechanical fields in transparent soft solids. By integrating scanning light-sheet microscopy with mechanical loading and sensing, the system enables time-resolved three-dimensional reconstruction of crack surfaces, displacement fields, and derived mechanical quantities in the far-field. We perform benchmark tests to test the experimental pipeline, followed by examples of crack propagation measurements. While demonstrated in the context of fracture, the methodology is broadly applicable to a wide range of problems involving fast three-dimensional deformation in transparent materials and systems.

\newpage
\appendix
% \section{Appendices}
% \subsection{Comparison between parabolic fitting and far field loading}
\section{Photographic overview of experimental platform}\label{appx:photo}

\begin{figure}[!h]
    \centering
    \includegraphics[width=0.5\linewidth]{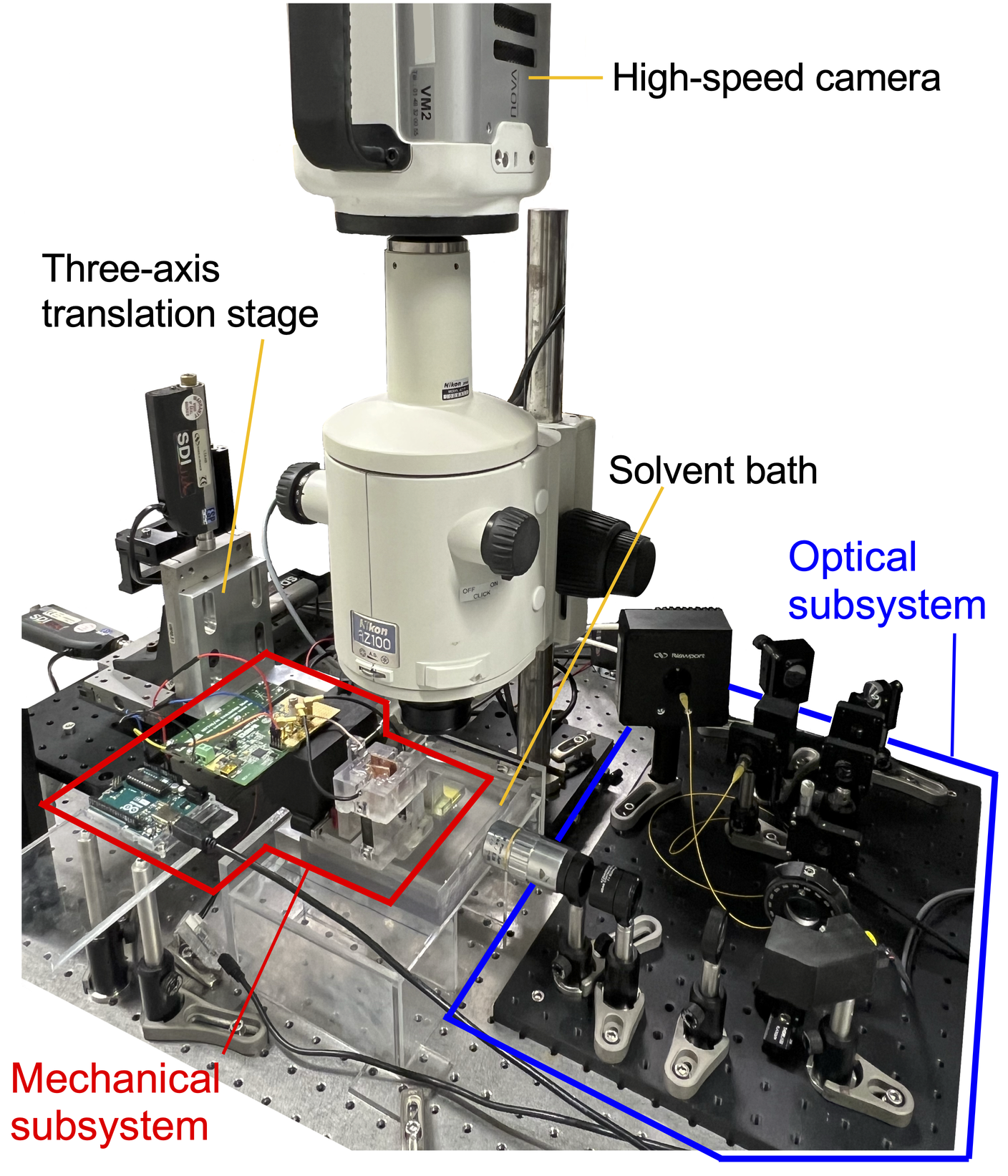}
    \caption{Photographic overview of the experimental platform. The integrated setup is categorized into mechanical and optical subsystems (detailed in Fig.~\ref{fig:mechanical_subsystem} and Fig.~\ref{fig:optical subsystem}, respectively). The cracked sample is immersed in index matching solvent. High-speed 3D datasets are captured by scanning a thin laser sheet across the sample thickness, recorded by a camera positioned normal to the scanning plane.}
    \label{fig:photo}
\end{figure}

Fig.~\ref{fig:photo} provides the photographic overview of the integrated platform.

\section{Calibration of mechanical subsystem}\label{appx: mechanical calibration}
\begin{figure}[h!]
    \centering
    \includegraphics[width=0.9\linewidth]{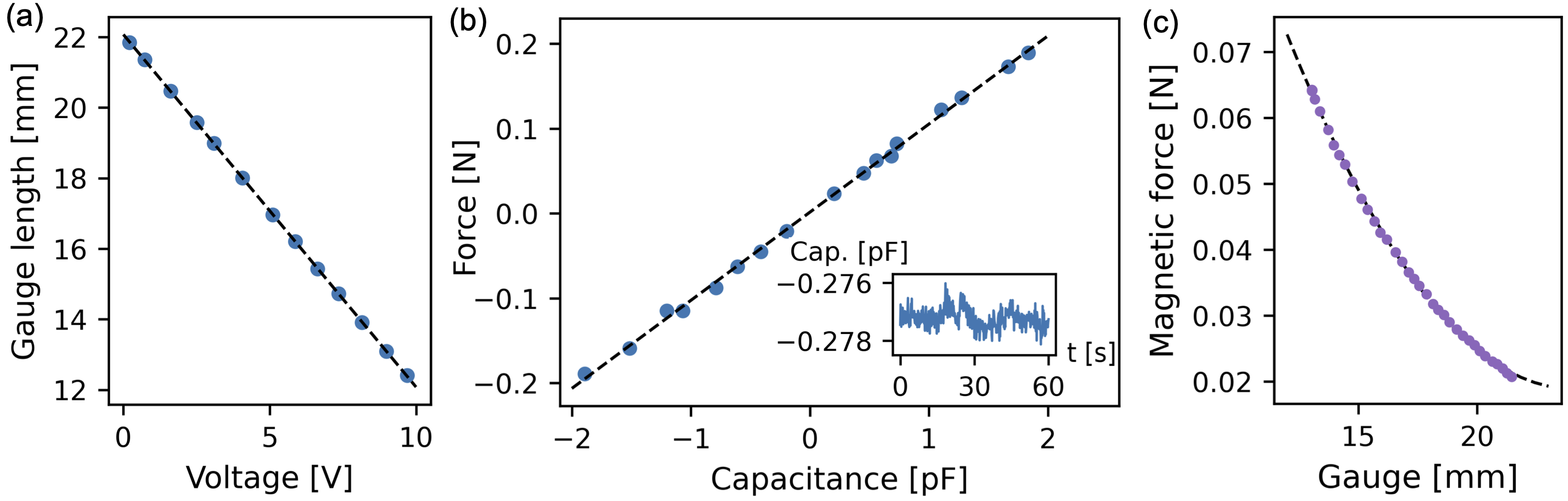}
    \caption{Calibration of sensors in the mechanical subsystem. (a) Calibration of the LVDT showing the linear relationship between gauge length and output voltage as $\mathrm{Gauge} = (-0.999\,\mathrm{mm/V})\,\mathrm{Voltage} + 22.071\,\mathrm{mm}$. (b) Calibration of the differential capacitance force sensor. The linear relation between the force and the capacitance is $\mathrm{Force} = (0.104\,\mathrm{N/pF})\,\mathrm{Cap}$. Inset: fluctuation of the capacitance at fixed force measured over 1 minute. The noise level (standard deviation) is \SI{0.0003}{pF}. (c) Calibration of magnetic force between the grips. The magnetic force needs to be subtracted when the sample is loaded. The empirical relation between the magnetic force and the gauge is $\mathrm{Force} = (3.75\times10^{-4}\,\mathrm{N/mm^{2}})\,\mathrm{Gauge}^2 - (1.80\times10^{-2}\,\mathrm{N/mm})\,\mathrm{Gauge} + 0.234\,\mathrm{N}$.}
    \label{fig:mechanical_cal}
\end{figure}

The mechanical subsystem imposes far-field stretch and measures both gauge length and force. The calibrations of the gauge and force measurements are shown in Fig.~\ref{fig:mechanical_cal}.

The displacement of the tensile stage is measured using a linear variable differential transformer (LVDT). The gauge length varies linearly with the output voltage signal, yielding
\begin{equation}
    \mathrm{Gauge} = (-0.999\,\mathrm{mm/V})\,\mathrm{Voltage} + 22.071\,\mathrm{mm},
\end{equation}
where the offset $22.071 \ \mathrm{[mm]}$ is calibrated with the prescribed initial separation distance and is fixed for all experiments.

The applied force is measured using a differential capacitive sensor. The calibration in Fig.~\ref{fig:mechanical_cal}(b) shows a linear relation between force and capacitance,
\begin{equation}
    \mathrm{Force} = (0.104\,\mathrm{N/pF})\,\mathrm{Cap}.
\end{equation}
The noise level of the capacitive force sensor is quantified by measuring the capacitance at fixed load over one minute, with a standard deviation of \SI{0.0003}{pF} as shown in the inset of Fig.~\ref{fig:mechanical_cal}(b). Because the grips are magnetically coupled, the magnetic background force is measured separately as a function of gauge as shown in Fig.~\ref{fig:mechanical_cal}(c), which needs to be subtracted from the raw force.

Note that slow thermal drift may occur, which can shift the absolute capacitance offset over time. In practice, the slope of the calibration remains constant, while the zero-force reference may shift slightly; therefore, the force is re-zeroed at the beginning of each experiment when the sample is flat and unstretched.

\section{Calibration of optical subsystem} \label{appx: cal optical}

\begin{figure}[h]
    \centering
    \includegraphics[width=1\linewidth]{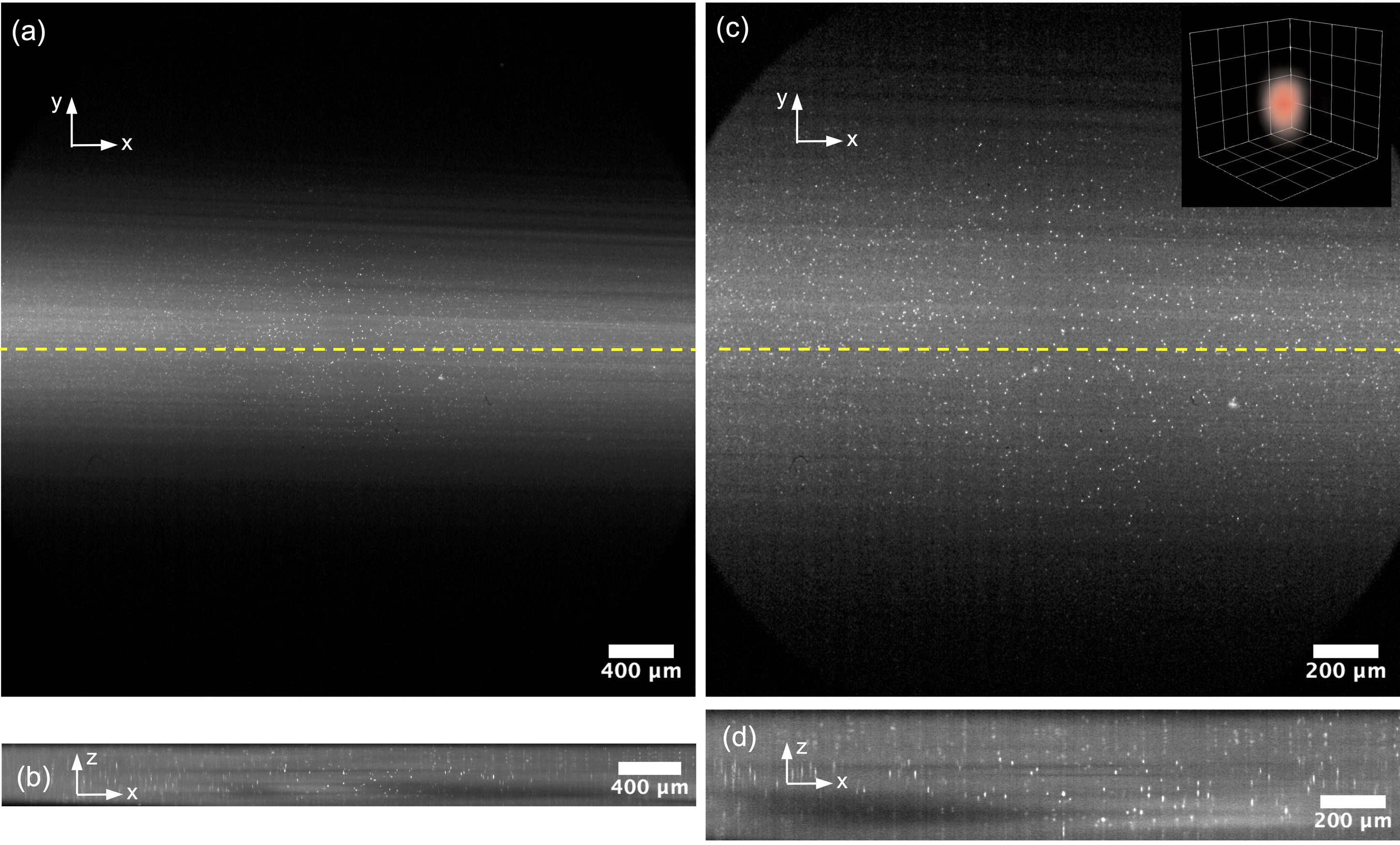}
    \caption{Calibration of laser sheet in the optical subsystem. (a-d) 
    Particle field captured using 4$\times$ ((a-b)) and 8$\times$ ((c-d)) zooms and their $z$-slices along the yellow dashed lines. Inset of (b): Measured Point Spread Function (PSF) with the grid size of \SI{5}{\micro m}. 
}
    \label{figS:optical cal}
\end{figure}

The optical subsystem is based on scanning light-sheet microscopy, and the $z$-sectioning is one of the key parameters of the light-sheet performance. To ensure that the field of view is at the thinnest location of the laser sheet, we characterize the laser thickness by measuring $z$ sectioning of particle images at different magnifications of the macroscope (Fig.~\ref{figS:optical cal}). 

Tracer particles embedded in the gel are used to probe the effective point spread function (PSF). At 4x zoom (Fig.~\ref{figS:optical cal}(a–b)), the $z$-slices along the dashed line reveal that particles are the thinnest in $z$ in the center region of the field, while appear elongated away from the center. This variation reflects the thickness profile of the light sheet in the $x$ direction. While at 8x zoom (Fig.~\ref{figS:optical cal}(c–d)), the $z$ particle extent is more uniform across the field of view. A 3D PSF is shown in the inset of Fig.~\ref{figS:optical cal}, providing a direct estimate of the $xy$ and $z$ resolution. The calibration provides the known voxel size of the particles, which will be used in the particle tracking algorithm in the data processing.

\section{Data processing workflow for the fracture demonstration}\label{appx:data_process_workflow}

For the fracture demonstration, each volumetric image stack contains two complementary intensity signals: fluorescence from the dyed hydrogel bulk, used to segment the evolving crack surface, and scattered light from tracer particles, used to reconstruct the surrounding displacement field. The processing workflow therefore has two parallel branches. The segmentation branch follows the same general procedure described in~\cite{wei2026falling}, with parameters adjusted for the high-speed imaging data.

In the segmentation process, the raw image stacks are preprocessed by applying a Gaussian blur with standard deviations $(1,2,2)$ voxels in $(z,y,x)$. The intensity is then rescaled to $[0,200]$ and converted to 8-bit format. Each valid $z$ slice is thresholded and trimmed using the value specified in the metadata. Small defects are removed by connectivity-based opening and closing. The resulting slices are assembled into a three-dimensional binary mask, which is used to reconstruct the crack surface and crack-front geometry. For high-speed stacks, the workflow applies the motion correction given in Appendix~\ref{appx: surface motion correction} before evaluating the geometry.

In the particle tracking process, the displacement field is reconstructed by following the three-dimensional motion of the tracer particles. Each image stack represents one mechanical state of the sample, and the first stack defines the reference configuration with no external loading. The particle tracking therefore has three physical objectives: locate particle centers with sub-voxel precision, link the same material particles across stacks, and convert the resulting particle trajectories into local kinematic measurements.

The locating step detect the candidate particle centers using \texttt{trackpy.locate} with $\texttt{diameter}=(5,5,5)$ voxels, $\texttt{preprocess=True}$, and $\texttt{percentile}=98$, without prescribing an additional absolute intensity threshold or separation parameter. Each candidate position is then refined by fitting the raw intensity field in a local $7\times7\times7$ voxel window to a three-dimensional Gaussian profile,
\begin{equation}
    I(x,y,z)=I_0+A\exp\left[-\frac{(x-x_0)^2}{2\sigma_x^2}
-\frac{(y-y_0)^2}{2\sigma_y^2}
-\frac{(z-z_0)^2}{2\sigma_z^2}\right],
\end{equation}
where \((x_0,y_0,z_0)\) gives the refined particle center. After the Gaussian refinement, particles are filtered by mass, defined as the integrated particle intensity, and only detections above the 50th percentile within the same stack are retained. This median-mass filter removes weak or ambiguous detections before particle linking. The choice of localization diameter, Gaussian refinement, and mass-filter threshold is evaluated in Appendix~\ref{appx:particle_tracking}.

% Fits are rejected when the refined center leaves the fitting window, the fitted amplitude is non-positive, or the fitted widths fall outside the accepted range. 

% All particle coordinates enter the linking stage in physical units. This unit conversion is necessary because the search radii, neighbor distances, and displacement consistency checks correspond to micrometer-scale motion rather than voxel-scale indexing.

The linking step follows the same two-stage strategy used in~\cite{wei2026falling}. First, particles are linked between adjacent stacks using a Python implementation of the RAFT algorithm~\cite{robert_style_track_raft_2021}. Because the deformation between consecutive stacks is small, this step provides reliable short-range links using a search radius of $50~\mu\mathrm{m}$, 15 neighboring particles for local consistency checking, and an outlier threshold of $10~\mu\mathrm{m}$.

These adjacent-stack links are then used only to construct a cumulative displacement predictor from the reference stack to each target stack. The final particle trajectories are obtained by directly linking particles from the reference stack to each target stack using \texttt{trackpy.link\_df\_iter}, with the cumulative predictor providing the expected particle positions. The final search is performed within $20~\mu\mathrm{m}$ of the predicted position, giving one-to-one particle identities between the reference and deformed configurations.

For each linked particle, the displacement vector is
\begin{equation}
    \mathbf{u}_p^{(i)} = \mathbf{x}_p^{(i)} - \mathbf{X}_p ,
\end{equation}
where $\mathbf{X}_p$ is the reference position of particle $p$ and $\mathbf{x}_p^{(i)}$ is its position in stack $i$. For high-speed stacks, the workflow applies the motion correction given in Appendix~\ref{appx:particle motion correction} before evaluating then displacement. 

The workflow then filters the raw displacement field by local mechanical consistency. For each particle, the workflow compares its displacement with the displacement distribution of its 15 nearest neighbors in the reference configuration. The filter removes a particle if any displacement component differs from the local neighbor mean by more than three local standard deviations or by more than $10~\mu\mathrm{m}$. This filter removes isolated mismatches while preserving spatially coherent deformation.

The deformation gradient tensor is then estimated from the filtered particle displacement field. For each particle, its 15 nearest neighbors define a local set of relative position vectors $\Delta \mathbf{X}$ in the reference configuration and $\Delta \mathbf{x}$ in the deformed configuration. The local deformation gradient $\mathbf{F}$ is then obtained by linear least-squares fitting,
\begin{equation}
    \Delta \mathbf{x} = \mathbf{F}\Delta \mathbf{X}.
\end{equation}
No interpolation onto a regular grid is applied. The strain-energy density is then computed using the incompressible neo-Hookean form,
\begin{equation}
    W = \frac{\mu}{2}\left[\mathrm{tr}\left(\mathbf{F}\mathbf{F}^{\mathrm{T}}\right)-3\right],
\end{equation}
with $\mu=\SI{20}{kPa}$.

\section{Particle localization parameter sweep}\label{appx:particle_tracking}
The particle-localization parameters are optimized by evaluating the localization results on a representative three-dimensional stack from the translation benchmark dataset. The goal is to reduce subpixel localization bias while retaining a sufficiently dense and robust particle set for the subsequent kinematic reconstruction.

The subpixel localization bias is assessed from the fractional-pixel positions of the detected particle centers. Pixel locking is quantified using
\begin{equation}
    \mathrm{PL}=\sqrt{\left\langle \left(p_i-1\right)^2\right\rangle},
\end{equation}
where $p_i$ is the normalized density of fractional-pixel positions in each bin. With this definition, $\mathrm{PL}=0$ corresponds to a uniform fractional-pixel distribution, while larger values indicate stronger pixel locking. The metric is calculated separately for the $x$, $y$, and $z$ coordinates.

\begin{figure}[!h]
    \centering
    \includegraphics[width=1\linewidth]{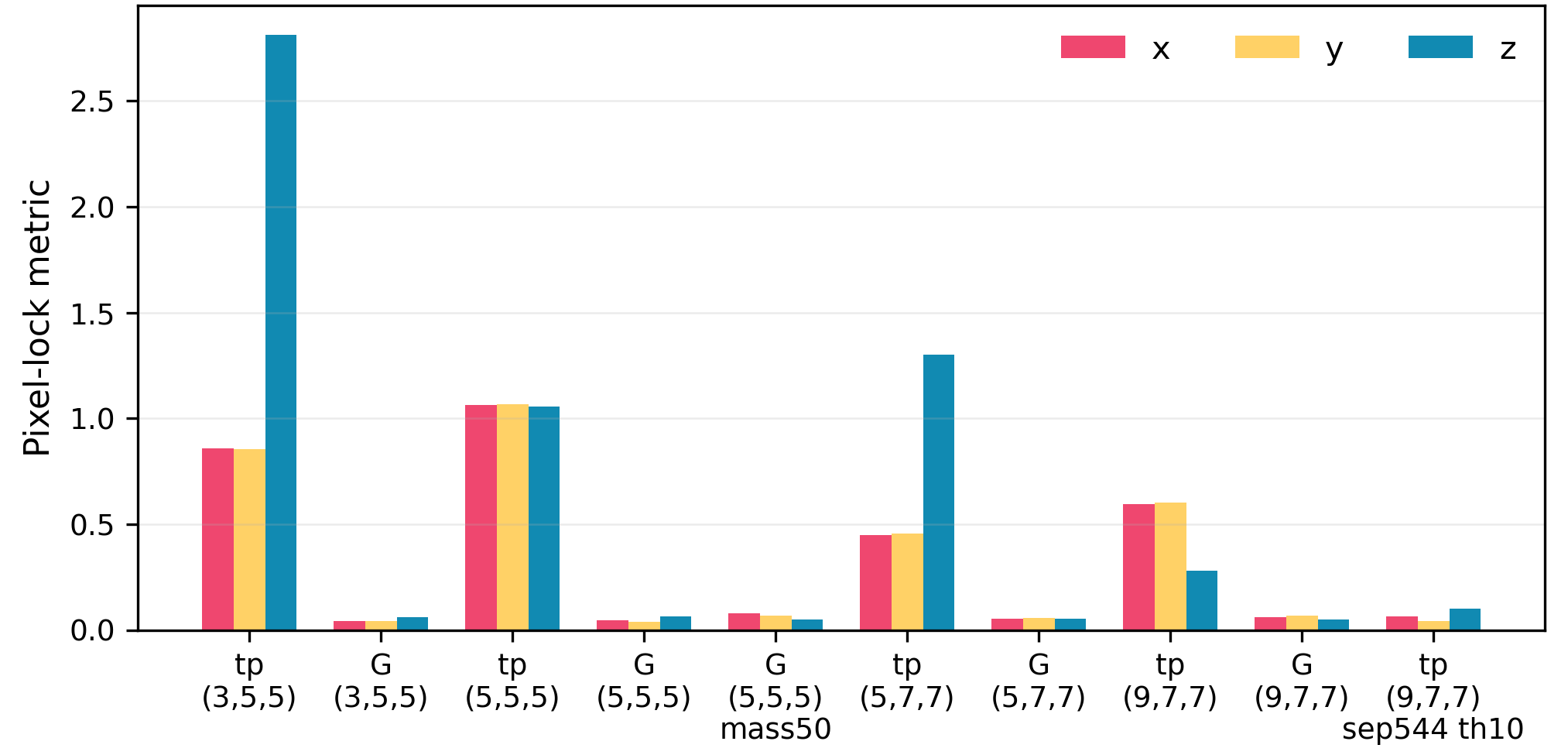}
    \caption{Pixel-locking metric for the localization parameter comparison. Bars show PL for the fractional $x$, $y$, and $z$ coordinates after the initial localization step in \texttt{trackpy.locate} (tp) and after local Gaussian subpixel refinement (G). Labels below each group indicate the locating diameter in $(z,y,x)$ voxels. The percentile-based cases use \texttt{preprocess=True} and \texttt{percentile}=98, with default \texttt{separation} or \texttt{threshold}. The group labeled \texttt{mass50} corresponds to the Gaussian-refined $(5,5,5)$ result after applying a 50th-percentile mass filter. The group labeled \texttt{sep544 th10} corresponds to the setting with \(\texttt{diameter}=(9,7,7)\), \(\texttt{separation}=(5,4,4)\), \(\texttt{smoothing\_size}=(9,7,7)\), and \(\texttt{threshold}=10\).}
\label{figS:locating_parameter_pixel_lock_comparison}
\end{figure}

\begin{figure}[!h]
    \centering
    \includegraphics[width=1\linewidth]{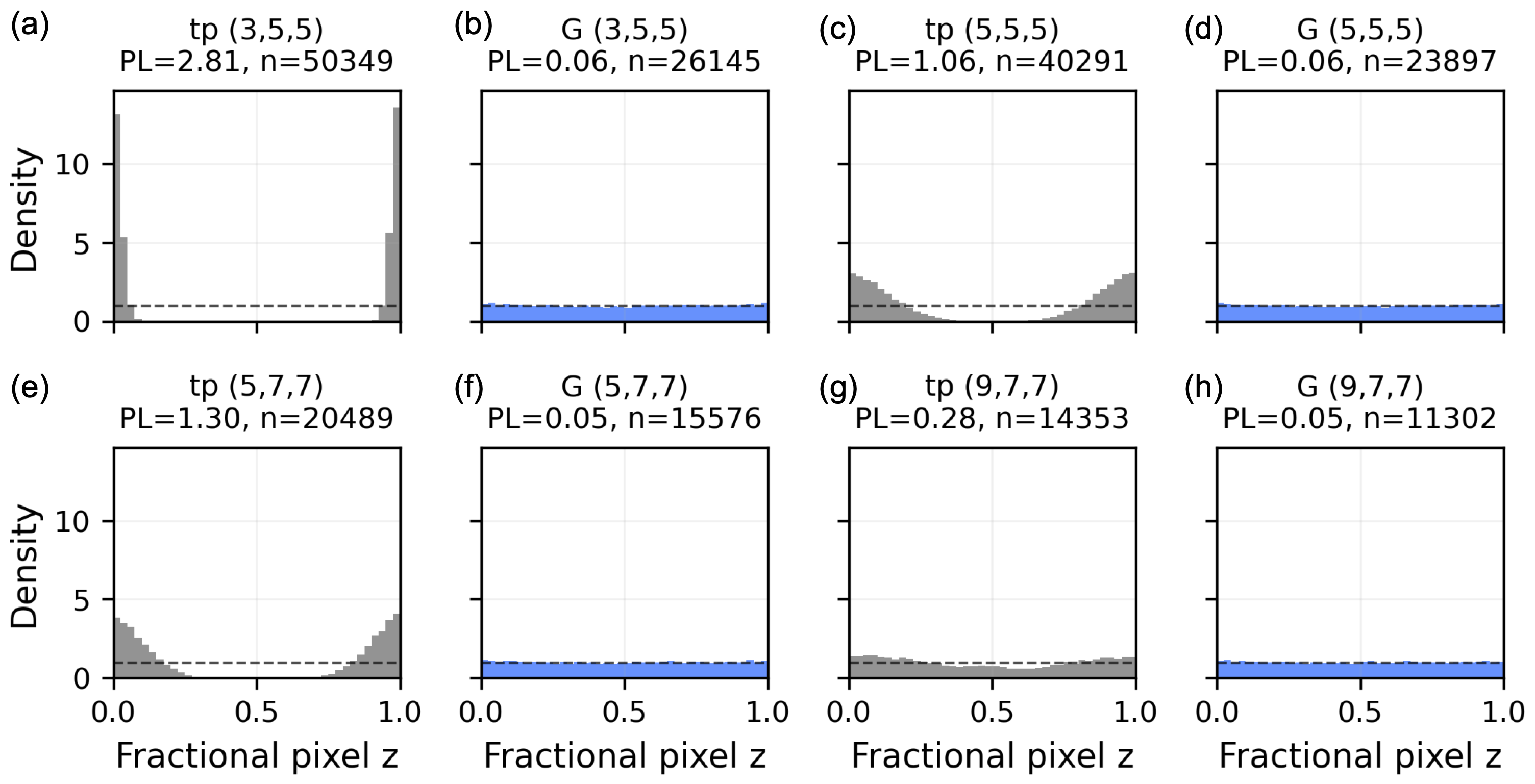}
    \caption{Fractional $z$-pixel distributions for the localization diameter sweep. Each panel shows the result for one locating diameter, comparing the initial \texttt{trackpy.locate} localized positions (tp) with the Gaussian-refined positions (G). The dashed horizontal line marks the uniform density expected in the absence of pixel locking. Panel titles report the corresponding PL value and the number of localized particles.}
    \label{figS:fractional_z_diameter}
\end{figure}

Candidate particle centers are first identified using \texttt{trackpy.locate}. Using \texttt{preprocess=True} and \texttt{percentile}=98, four locating diameters are tested: $(3,5,5)$, $(5,5,5)$, $(5,7,7)$, and $(9,7,7)$ voxels in $(z,y,x)$. For each diameter, the initial localized coordinates are compared with the coordinates obtained after local three-dimensional Gaussian refinement described in Appendix~\ref{appx:data_process_workflow}. The resulting PL values are shown in Fig.~\ref{figS:locating_parameter_pixel_lock_comparison}, and the corresponding fractional-$z$ distributions are shown in Fig.~\ref{figS:fractional_z_diameter}. These comparisons show that the Gaussian refinement substantially reduces the fractional-pixel bias, especially in the $z$ direction. The same PL comparison also includes the selected $(5,5,5)$ result after a 50th-percentile mass filter and the specified setting with $\texttt{diameter}=(9,7,7)$, $\texttt{separation}=(5,4,4)$, $\texttt{smoothing\_size}=(9,7,7)$, and $\texttt{threshold}=10$. A full least-squares refinement using \texttt{trackpy.refine\_leastsq} is also tested for the same $(5,5,5)$, percentile-98 localization setting. Although it gives low PL values, the \texttt{trackpy.refine\_leastsq} is substantially more computationally expensive and produces a small number of failed or iteration-limited fits. Thus, the local Gaussian refinement is used for the subsequent workflow.

\begin{figure}[!h]
    \centering
    \includegraphics[width=1\linewidth]{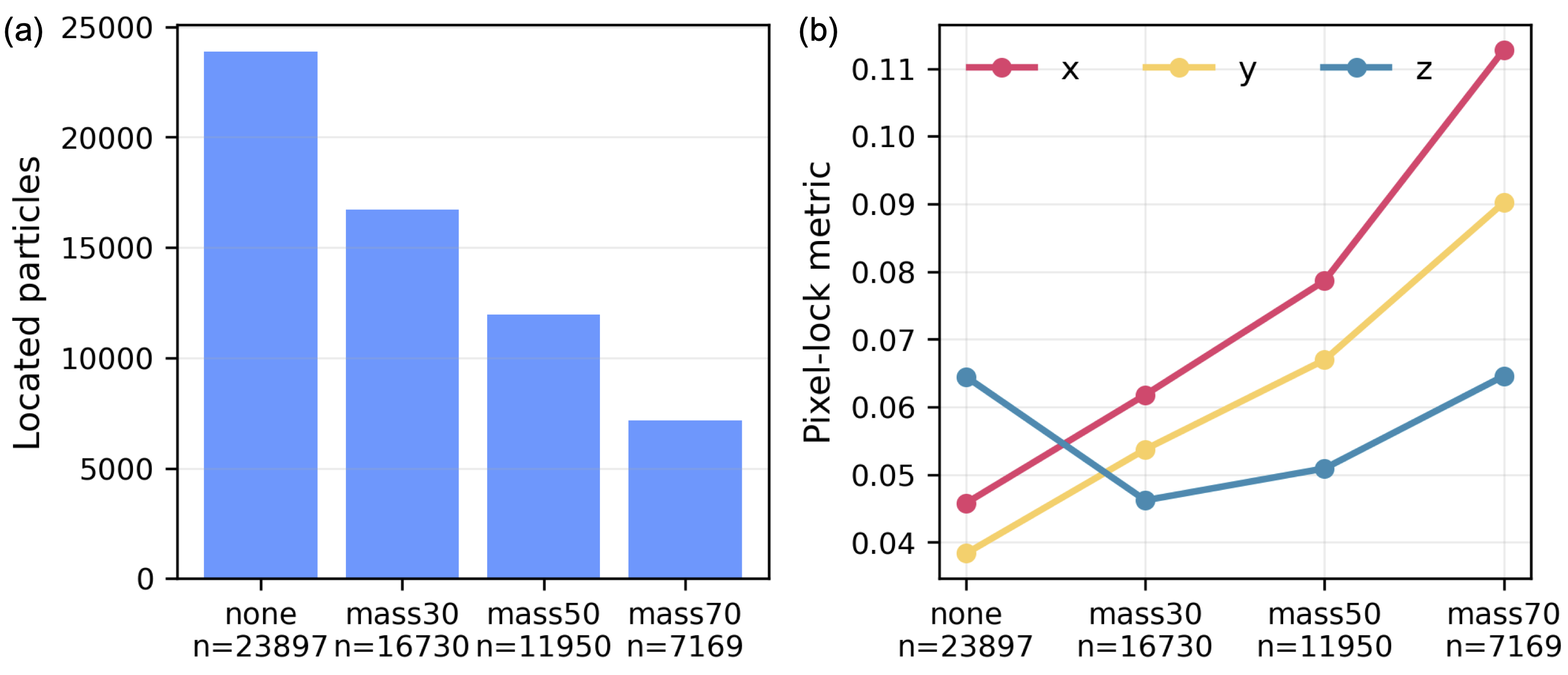}
    \caption{Effect of mass filtering on the selected Gaussian-refined localization result. (a) Number of retained particles after applying no mass filter or after retaining only particles above the 30th, 50th, or 70th percentile of the particle-mass distribution. (b) PL for the retained particles in $x$, $y$, and $z$.}
    \label{figS:mass_filter_effect}
\end{figure}

The effect of mass filtering is evaluated for the Gaussian-refined $(5,5,5)$ result in Fig.~\ref{figS:mass_filter_effect}. Increasing the mass threshold removes weak detections and reduces the number of particles available for tracking, but it does not improve PL. The 50th-percentile mass filter is therefore selected as a practical compromise between rejecting weak or ambiguous detections and preserving dense spatial sampling for particle linking and kinematic field reconstruction.

\begin{figure}[!h]
    \centering
    \includegraphics[width=1\linewidth]{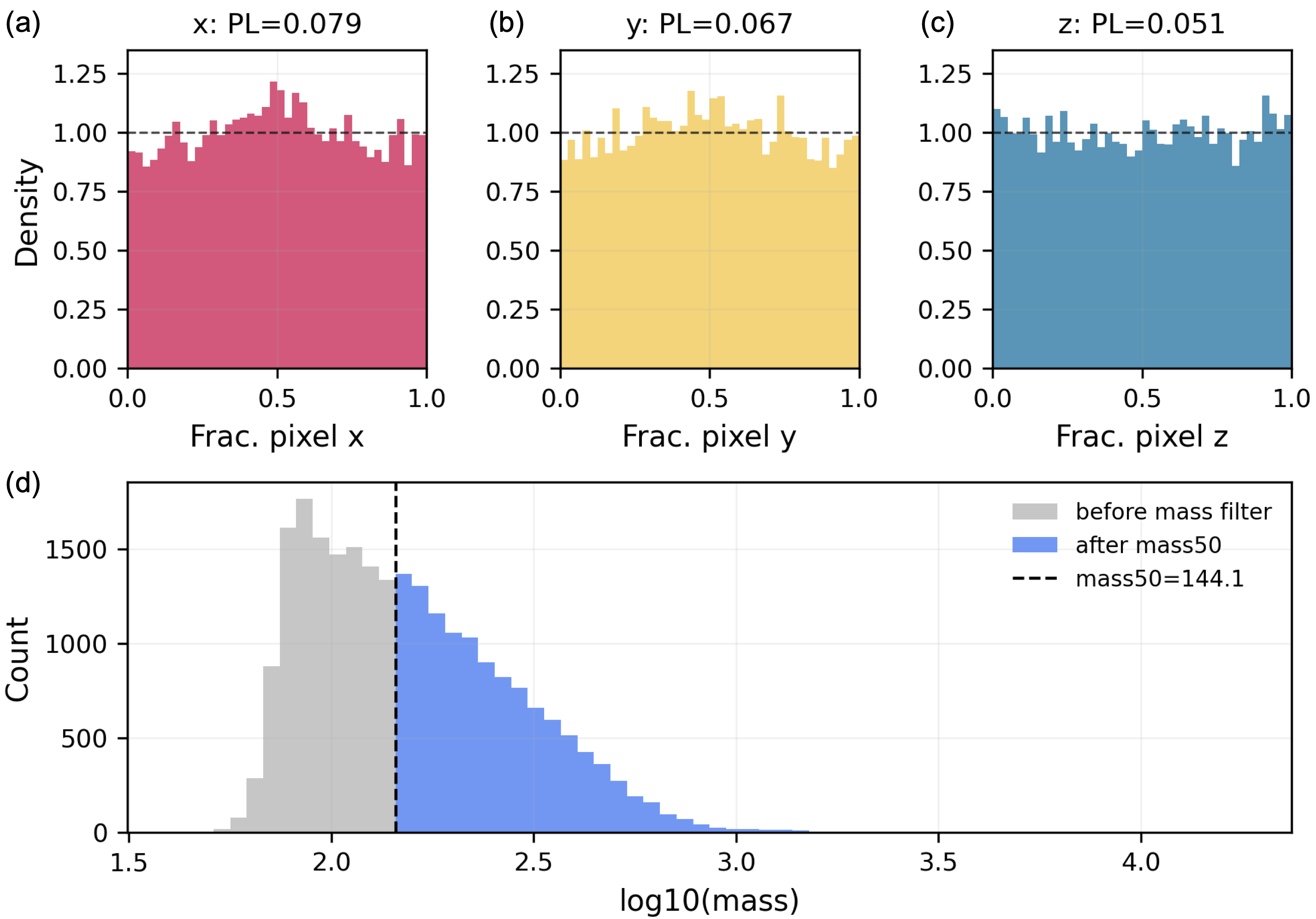}
    \caption{Selected particle-localization setting evaluated on one three-dimensional image stack from the translation benchmark dataset. (a-c) Fractional-pixel density distributions of the located particles after the full localization procedure, using a particle diameter of $(5,5,5)$ voxels, an intensity percentile of 98, local three-dimensional Gaussian subpixel refinement, and a 50th-percentile mass filter. The dashed horizontal line marks the uniform density expected in the absence of pixel locking. The pixel-locking metric is defined as $\mathrm{PL}=\sqrt{\langle (p_i-1)^2\rangle}$, where $p_i$ is the normalized density in each fractional-pixel bin. (d) Particle-mass distribution before and after applying the 50th-percentile mass filter. The dashed vertical line marks the median-mass threshold used to remove weak detections before particle linking and kinematic reconstruction.}
    \label{fig:particle_locating}
\end{figure}

Based on these comparisons, the selected localization procedure is \texttt{trackpy.locate} with \(\texttt{diameter}=(5,5,5)\), \(\texttt{preprocess=True}\), and \(\texttt{percentile}=98\), followed by local three-dimensional Gaussian refinement and a 50th-percentile mass filter. This setting gives nearly the same mean PL as the smaller $(3,5,5)$ diameter, while using a less aggressive axial seed size, and retains more particles than the larger diameter settings. For the representative translation-benchmark stack, the final setting retains $11950$ particles and gives $\mathrm{PL}_x=0.0786$, $\mathrm{PL}_y=0.0670$, and $\mathrm{PL}_z=0.0509$. The localization result of this selected setting is summarized in Fig.~\ref{fig:particle_locating}, where the fractional-pixel distributions remain close to uniform in all three directions and the applied median-mass threshold is shown explicitly.

% Gaussian refinement flattens the fractional-$z$ distributions for all tested diameters, whereas the initial localized positions remain biased toward preferred voxel phases.

% Increasing the mass threshold removes weak detections and reduces the number of particles available for tracking, but it does not improve PL. The median-mass filter is used as a compromise between rejecting weak detections and preserving dense spatial sampling for particle linking and kinematic reconstruction.

\section{Motion correction for particles}\label{appx:particle motion correction}

During the volumetric scanning, a three-dimensional stack is not acquired instantaneously. Instead, optical slices are recorded sequentially along the scanning direction $z$. As a consequence, each particle within a given stack is imaged at a slightly different physical time depending on its $z$ position. When the material is deforming rapidly, for example during crack propagation, this sequential acquisition introduces a systematic temporal bias inside each stack. If uncorrected, this effect leads to artificial distortions in the reconstructed three-dimensional displacement field and therefore in derived quantities such as the strain, the deformation gradient, and the elastic energy density. To remove this bias, particle positions are temporally corrected so that all coordinates correspond to a common acquisition time.

\begin{figure}[h]
    \centering
    \includegraphics[width=0.9\linewidth]{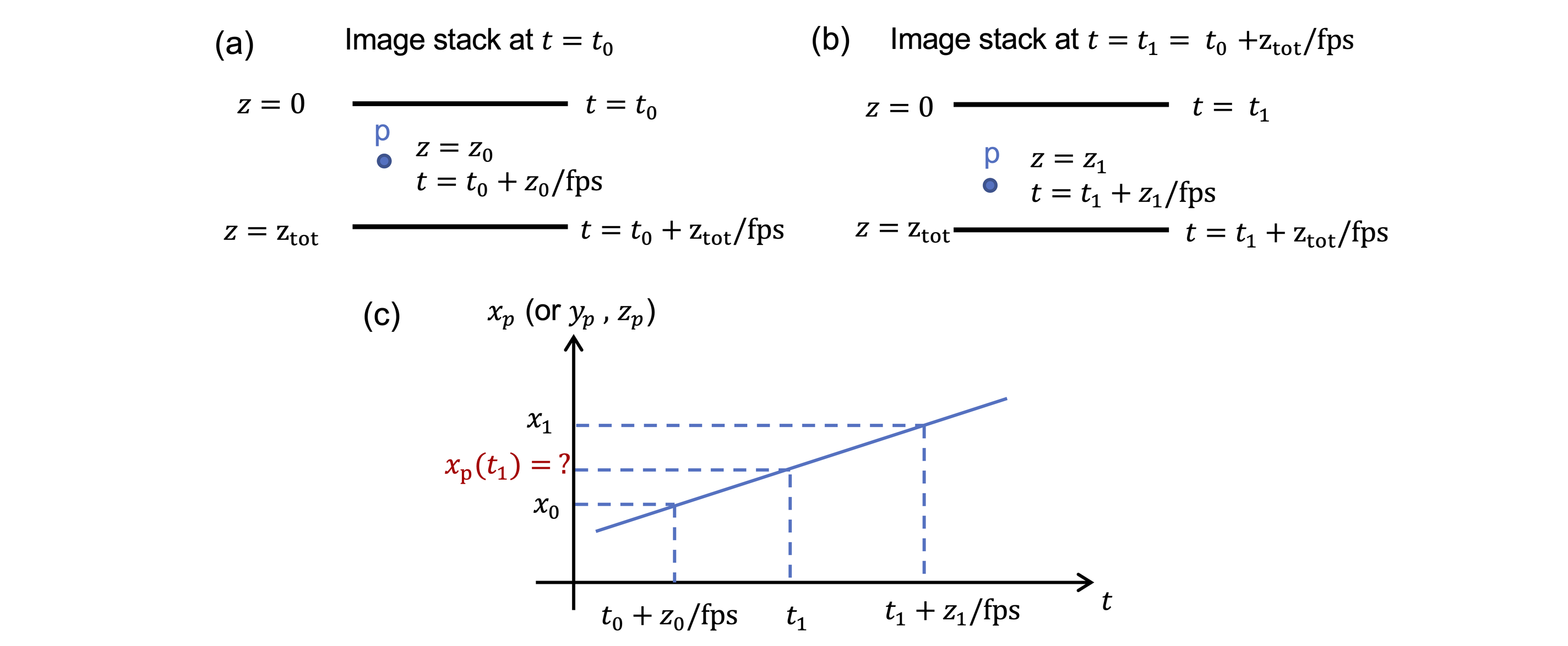}
    \caption{Schematic of the particle motion correction. (a) The laser sheet scans from $z = 0$ to $z = z_\mathrm{tot}$, with a frequency equal to the frame rate of the high-speed camera. The time interval between two $z$ slices is $1/\mathrm{fps}$. For an image stack acquired at $t= t_0$, the scanning starts at $(z = 0, \ t = t_0)$ and finishes scan at $(z = z_\mathrm{tot}/\mathrm{fps}, \ t = t_0 + z_\mathrm{tot}/\mathrm{fps})$. Within this stack, the laser sheet reaches a particle $p$ at $t = t_0 + z_0/\mathrm{fps}$, where $z_0$ is the particle's $z$ position (in pixel) in this image stack. (b) For the same particle $p$, within the image stack acquired at $t = t_1$, the time when the laser sheet reaches the particle is $t = t_1 + z_1/\mathrm{fps}$, where $z_1$ is the particle's $z$ position (in pixel) in current image stack. (c) To calculate the actual position of particle $p$ at time $t_1$, we use linear interpolation of the particle positions acquired in the two consecutive measurements at $t = t_0 + z_0/\mathrm{fps})$ and $t = t_1 + z_1/\mathrm{fps})$.}
    \label{figS: particle motion correction}
\end{figure}

We correct the particle motions with linear interpolation between two consecutive high-speed stacks. Because the laser sheet scans sequentially along the $z$ direction, particles within a single volumetric stack are not recorded at the same physical time. Instead, each $z$ slice is acquired with a delay of $1/\mathrm{fps}$ relative to the previous one, such that the total acquisition time of one stack is $z_\mathrm{tot}/\mathrm{fps}$ (Fig.~\ref{figS: particle motion correction}a). For a stack nominally labeled at $t=t_0$, scanning starts at $(z=0,\ t=t_0)$ and ends at $(z=z_\mathrm{tot},\ t=t_0+z_\mathrm{tot}/\mathrm{fps})$. A particle located at slice index $z_0$ is therefore recorded at the actual time
\begin{equation}
    t = t_0 + z_0/\mathrm{fps}.
\end{equation}
In the subsequent stack labeled at $t=t_1=t_0+z_\mathrm{tot}/\mathrm{fps}$, the same particle appears at slice index $z_1$ and is recorded at
\begin{equation}
    t = t_1 + z_1/\mathrm{fps},
\end{equation}
as illustrated in Fig.~\ref{figS: particle motion correction}(b). Thus, even though the stacks are indexed by $t_0$ and $t_1$, the particle positions within them correspond to slightly different physical times that depend on their instantaneous $z$ coordinates.

To obtain the particle position at a common reference time (e.g., $t=t_1$), we linearly interpolate its trajectory between the two consecutive measurements taken at $t_0 + z_0/\mathrm{fps}$ and $t_1 + z_1/\mathrm{fps}$ (Fig.~\ref{figS: particle motion correction}c). Denoting the actual particle position as $x_p(t_1)$ at time $t_1$, we assume locally linear motion over the short inter-stack interval and compute

\begin{equation}
x_p(t_1) =
x_0 +
\frac{
t_1 - \left( t_0 + \dfrac{z_0}{\mathrm{fps}} \right)
}{
\left( t_1 + \dfrac{z_1}{\mathrm{fps}} \right)
-
\left( t_0 + \dfrac{z_0}{\mathrm{fps}} \right)
}
\left( x_1 - x_0 \right)
= 
x_0
+
\frac{
z_{\mathrm{tot}} - z_0
}{
z_{\mathrm{tot}} + z_1 - z_0
}
\left( x_1 - x_0 \right).
\end{equation}
The same procedure is applied to $y_p$ and $z_p$.

\section{Motion correction for crack surface geometry}\label{appx: surface motion correction}
\begin{figure}
    \centering
    \includegraphics[width=1\linewidth]{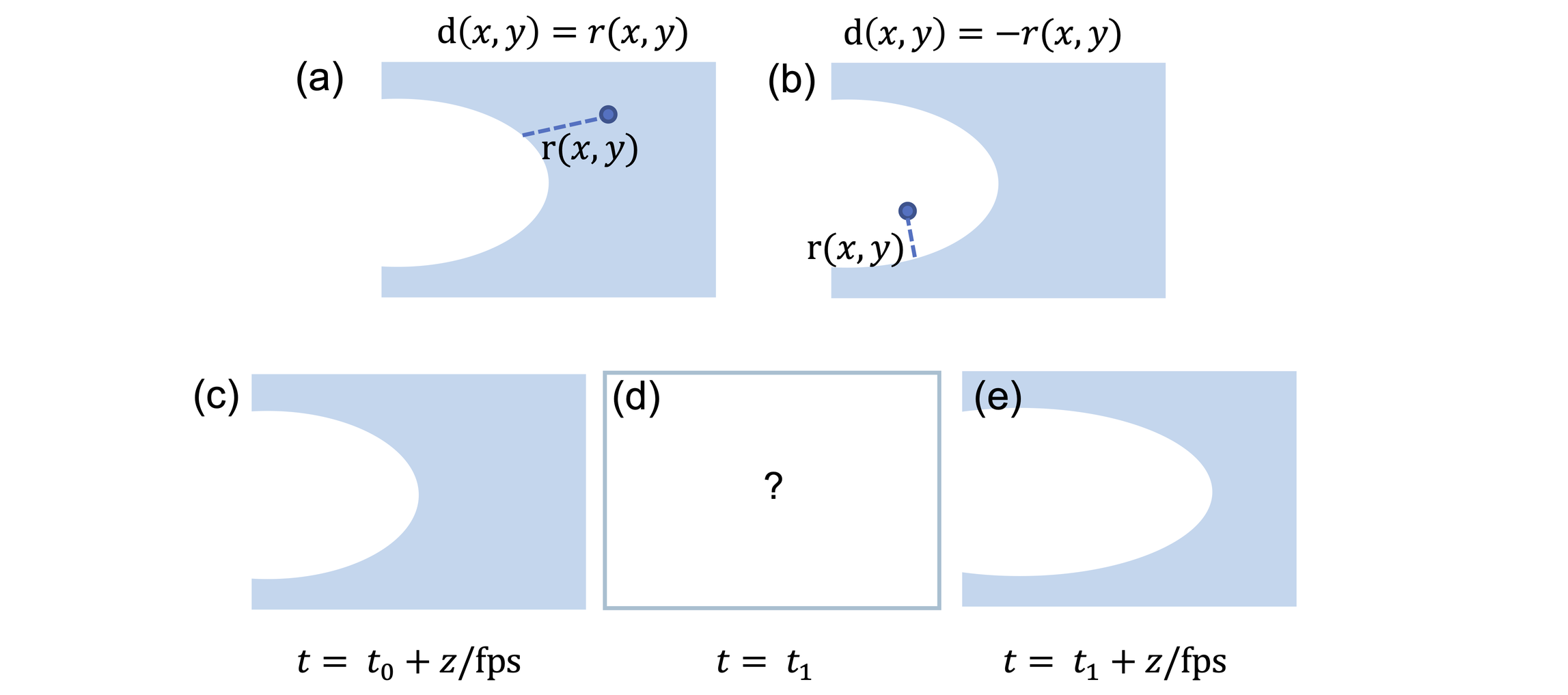}
    \caption{Schematic of crack surface motion correction based on the signed distance field. (a) For a pixel located outside the gel bulk, the signed distance is positive, $d(x,y)=r(x,y)$, where $r(x,y)$ is the minimum distance to the crack boundary. (b) For a pixel located inside the gel bulk, the signed distance is negative, $d(x,y)=-r(x,y)$. Thus, the crack surface is defined by the zero level set, $d=0$. (c-e) Within a volumetric stack acquired at nominal time $t=t_0$, each $z$ slice is recorded at the physical time $t=t_0+z/\mathrm{fps}$ due to sequential scanning. Within a volumetric stack acquired at nominal time $t=t_1$, the same $z$ slice is taken at time $t=t_1 + z/\mathrm{fps}$. To obtain the crack geometry at a common reference time $t_1$, the signed distance fields from two consecutive stacks are linearly interpolated in time. The corrected crack surface at $t_1$ is defined by the zero level set of the interpolated signed distance field, i.e. at $d(x,\ y,\ t_1) = 0$.}
    \label{figS: crack surface motion correction}
\end{figure}

The motion correction for the crack surface geometry follows a similar idea as the particle motion correction. The crack surface is reconstructed from a binary mask in each $z$ slice. From this mask, we examine a signed distance field $d(x,y)$, defined as the minimum Euclidean distance to the boundary with a sign determined by the pixel location: $d<0$ outside the gel and $d>0$ inside (Fig.~\ref{figS: crack surface motion correction}(a)(b)). The crack surface is then represented implicitly as the zero level set
\begin{equation}
    d(x,y) = 0.
\end{equation}

As in the particle motion correction case, sequential scanning along the $z$ direction introduces a time offset within each volumetric stack. For a stack nominally labeled at $t=t_0$, the slice at position $z$ is acquired at the physical time
\begin{equation}
    t = t_0 + z/\mathrm{fps}.
\end{equation}
Therefore, the signed distance field associated with that slice does not correspond to a single global time but to a $z$-dependent acquisition time (Fig.~\ref{figS: crack surface motion correction}(c)). 

To remove the motion artifact, we apply the same temporal interpolation strategy used for particle motion correction. For two consecutive stacks labeled at $t_0$ and $t_1=t_0+z_{\mathrm{tot}}/\mathrm{fps}$, we treat the signed distance field at each pixel as evolving linearly in time over the short inter-stack interval. For a given slice at depth $z$, we interpolate the signed distance values between their physical acquisition times, expressed as
\begin{equation}
\begin{aligned}
     d(x,\ y,\ t_1) &= d(x,\ y,\ t_0+\frac{z}{\mathrm{fps}})\cdot\frac{(t_1+z/\mathrm{fps}) - t_1}{t_1 - t_0} 
    + d(x,\ y,\ t_1+\frac{z}{\mathrm{fps}})\cdot\frac{t_1-(t_0+z/\mathrm{fps})}{t_1 - t_0} 
    \\
    &=
    d(x,\ y,\ t_0+\frac{z}{\mathrm{fps}})\cdot\frac{z}{z_\mathrm{tot}} 
    + d(x,\ y,\ t_1+\frac{z}{\mathrm{fps}})\cdot\frac{z_\mathrm{tot} - z}{z_\mathrm{tot}}.
\end{aligned}
\end{equation}
The crack surface at nominal time $t_1$ is then defined as the zero level set of the interpolated signed distance field, i.e. at $d(x,\ y,\ t_1) = 0$. 

\paragraph{Ethical Statement:} The authors declare no conflicts of interest. This paper is not under consideration with any other publisher.

\bibliography{sn-bibliography}

@techreport{menter_acrylamide,
  author      = {Menter, Paul},
  title       = {Acrylamide Polymerization: A Practical Approach},
  institution = {Bio-Rad Laboratories, Inc.},
  type        = {Bulletin},
  number      = {1156},
  address     = {Hercules, CA},
  year        = {2000},
  note        = {Electrophoresis white paper, Ver F},
  url         = {https://www.bio-rad.com/webroot/web/pdf/lsr/literature/Bulletin_1156.pdf},
}

@article{wang2023tensile,
  title={Tensile cracks can shatter classical speed limits},
  author={Wang, Meng and Shi, Songlin and Fineberg, Jay},
  journal={Science},
  volume={381},
  number={6656},
  pages={415--419},
  year={2023},
  publisher={American Association for the Advancement of Science}
}

@article{kim2021measuring,
  title={Measuring surface tensions of soft solids with huge contact-angle hysteresis},
  author={Kim, Jin Young and Heyden, Stefanie and Gerber, Dominic and Bain, Nicolas and Dufresne, Eric R and Style, Robert W},
  journal={Physical Review X},
  volume={11},
  number={3},
  pages={031004},
  year={2021},
  publisher={APS}
}

@book{pawley2006handbook,
  title={Handbook of biological confocal microscopy},
  author={Pawley, James},
  volume={236},
  year={2006},
  publisher={Springer Science \& Business Media}
}

@article{amestoy_leblond,
  title = {Crack paths in plane situations—II. Detailed form of the expansion of the stress intensity factors},
  author = {Amestoy, M. and Leblond, J. B.},
  journal = {International Journal of Solids and Structures},
  volume = {29},
  number = {4},
  pages = {465--501},
  year = {1992}
}

@book{anderson,
  title = {Fracture mechanics: fundamentals and applications},
  author = {Anderson, Ted L.},
  edition = {4th},
  publisher = {CRC press},
  address = {Boca Raton},
  year = {2017}
}

@article{benkley_estimation_2023,
  title = {Estimation of the Deformation Gradient Tensor by Particle Tracking Near a Free Boundary with Quantified Error},
  author = {Benkley, T. and Li, C. and Kolinski, J.},
  journal = {Experimental Mechanics},
  volume = {63},
  number = {7},
  pages = {1255--1270},
  year = {2023}
}

@article{fineberg_marder_instability,
  title = {Instability in dynamic fracture},
  author = {Fineberg, Jay and Gross, Steven P. and Marder, M. and Swinney, Harry L.},
  journal = {Physical Review Letters},
  volume = {67},
  number = {4},
  pages = {457},
  year = {1991}
}

@book{freund,
  title = {Dynamic fracture mechanics},
  author = {Freund, Lambert Ben},
  publisher = {Cambridge university press},
  address = {Cambridge},
  year = {1998}
}

@article{goldman_boue_failing_2015,
  title = {Failing softly: a fracture theory of highly-deformable materials},
  author = {Goldman Boué, T. and Harpaz, R. and Fineberg, J. and Bouchbinder, E.},
  journal = {Soft Matter},
  volume = {11},
  number = {19},
  pages = {3812--3821},
  year = {2015}
}

@article{hassan_polyacrylamide_2022,
  title = {Polyacrylamide hydrogels. IV. Near-perfect elasticity and rate-dependent toughness},
  author = {Hassan, Sammy and Kim, Junsoo and Suo, Zhigang},
  journal = {Journal of the Mechanics and Physics of Solids},
  volume = {158},
  pages = {104675},
  year = {2022}
}

@article{kolvin_nonlinear_2017,
  title = {Nonlinear Focusing in Dynamic Crack Fronts and the Microbranching Transition},
  author = {Kolvin, Itamar and Fineberg, Jay and Adda-Bedia, Mokhtar},
  journal = {Physical Review Letters},
  volume = {119},
  number = {21},
  pages = {215505},
  year = {2017}
}

@article{kolvin_topological_2018,
  title = {Topological defects govern crack front motion and facet formation on broken surfaces},
  author = {Kolvin, Itamar and Cohen, Gil and Fineberg, Jay},
  journal = {Nature Materials},
  volume = {17},
  number = {2},
  pages = {140--144},
  year = {2018}
}

@article{lazarus2001crack_partI,
  title={Crack front rotation and segmentation in mixed mode I+ III or I+ II+ III. Part I: Calculation of stress intensity factors},
  author={Lazarus, V{\'e}ronique and Leblond, Jean-Baptiste and Mouchrif, Salah-Eddine},
  journal={Journal of the Mechanics and Physics of Solids},
  volume={49},
  number={7},
  pages={1399--1420},
  year={2001},
  publisher={Elsevier}
}

@article{leblond_theoretical_2011,
  title = {Theoretical analysis of crack front instability in mode I+III},
  author = {Leblond, Jean-Baptiste and Karma, Alain and Lazarus, V{\'e}ronique},
  journal = {Journal of the Mechanics and Physics of Solids},
  volume = {59},
  number = {9},
  pages = {1872--1887},
  year = {2011}
}

@article{li_crack_2023,
  title = {Crack tip kinematics reveal the process zone structure in brittle hydrogel fracture},
  author = {Li, Chenzhuo and Wei, Xinyue and Wang, Meng and Adda-Bedia, Mokhtar and Kolinski, John M.},
  journal = {Journal of the Mechanics and Physics of Solids},
  volume = {178},
  pages = {105330},
  year = {2023},
  doi = {10.1016/j.jmps.2023.105330}
}

@article{li_3d_2024,
  title = {3D characterization of kinematic fields and poroelastic swelling near the tip of a propagating crack in a hydrogel},
  author = {Li, Chenzhuo and Zubko, Danila and Delespaul, Damien and Kolinski, John Martin},
  journal = {International Journal of Fracture},
  volume = {248},
  number = {1-3},
  pages = {221--235},
  year = {2024},
  doi = {10.1007/s10704-024-00810-6}
}

@article{livne_breakdown_2008,
  title = {Breakdown of Linear Elastic Fracture Mechanics near the Tip of a Rapid Crack},
  author = {Livne, Ariel and Bouchbinder, Eran and Fineberg, Jay},
  journal = {Physical Review Letters},
  volume = {101},
  number = {26},
  pages = {264301},
  year = {2008},
  doi = {10.1103/PhysRevLett.101.264301}
}

@article{livne_near-tip_2010,
  title = {The Near-Tip Fields of Fast Cracks},
  author = {Livne, Ariel and Bouchbinder, Eran and Svetlizky, Ilya and Fineberg, Jay},
  journal = {Science},
  volume = {327},
  number = {5971},
  pages = {1359--1363},
  year = {2010},
  doi = {10.1126/science.1180476}
}

@misc{lubomirsky_facet_2024,
  title = {Facet formation in slow three-dimensional fracture},
  author = {Lubomirsky, Yuri and Bouchbinder, Eran},
  year = {2024},
  publisher = {arXiv},
  url = {http://arxiv.org/abs/2403.17781}
}

@article{pitrone_openspim_2013,
  title = {OpenSPIM: an open-access light-sheet microscopy platform},
  author = {Pitrone, Peter G. and Schindelin, Johannes and Stuyvenberg, Luke and Preibisch, Stephan and Weber, Michael and Eliceiri, Kevin W. and Huisken, Jan and Tomancak, Pavel},
  journal = {Nature Methods},
  volume = {10},
  number = {7},
  pages = {598--599},
  year = {2013},
  doi = {10.1038/nmeth.2507}
}

@article{pons_helical_2010,
  title = {Helical crack-front instability in mixed-mode fracture},
  author = {Pons, Antonio J. and Karma, Alain},
  journal = {Nature},
  volume = {464},
  number = {7285},
  pages = {85--89},
  year = {2010},
  doi = {10.1038/nature08862}
}

@article{rosen-levy,
  title = {How Fast Cracks in Brittle Solids Choose Their Path},
  author = {Rozen-Levy, Lital and Kolinski, John M. and Cohen, Gil and Fineberg, Jay},
  journal = {Physical Review Letters},
  volume = {125},
  pages = {175501},
  year = {2020}
}

@article{sommer_formation_1969,
  title = {Formation of fracture ‘lances’ in glass},
  author = {Sommer, Erwin},
  journal = {Engineering Fracture Mechanics},
  volume = {1},
  number = {3},
  pages = {539--546},
  year = {1969},
  doi = {10.1016/0013-7944(69)90010-1}
}

@article{steinhardt_geometric_2023,
  title   = {Geometric rules for the annihilation dynamics of step lines on fracture fronts},
  author  = {Steinhardt, Will and Rubinstein, Shmuel M.},
  journal = {Physical Review E},
  volume  = {107},
  number  = {5},
  pages   = {055003},
  year    = {2023},
  publisher = {APS}
}

@misc{robert_style_track_raft_2021,
  title = {track\_RAFT},
  author = {Style, Robert},
  year = {2021},
  url = {https://github.com/stylishr0b/track_RAFT}
}

@article{tanaka_discontinuous_1998,
  title = {Discontinuous crack fronts of three-dimensional fractures},
  author = {Tanaka, Yoshimi and Fukao, Koji and Miyamoto, Yoshihisa and Sekimoto, Ken},
  journal = {Europhysics letters},
  volume = {43},
  number = {6},
  pages = {664},
  year = {1998}
}

@article{wang_how_2022,
  title = {How hidden 3D structure within crack fronts reveals energy balance},
  author = {Wang, Meng and Adda-Bedia, Mokhtar and Kolinski, John M. and Fineberg, Jay},
  journal = {Journal of the Mechanics and Physics of Solids},
  volume = {161},
  pages = {104795},
  year = {2022},
  doi = {10.1016/j.jmps.2022.104795}
}

@article{wang_dynamics_2023,
  title = {Dynamics of three-dimensional stepped cracks, bistability, and their transition to simple cracks},
  author = {Wang, Meng and Adda-Bedia, Mokhtar and Fineberg, Jay},
  journal = {Physical Review Research},
  volume = {5},
  number = {1},
  pages = {L012001},
  year = {2023},
  doi = {10.1103/PhysRevResearch.5.L012001}
}

@article{wei_complexity_2024,
  title = {Complexity of crack front geometry enhances toughness of brittle solids},
  author = {Wei, Xinyue and Li, Chenzhuo and McCarthy, C{\'\i}an and Kolinski, John M.},
  journal = {Nature Physics},
  year = {2024},
  doi = {10.1038/s41567-024-02435-x}
}

@article{henry2024pinning,
  title={Pinning of crack fronts by hard and soft inclusions: A phase field study},
  author={Henry, Herv{\'e}},
  journal={Physical Review E},
  volume={109},
  number={2},
  pages={025002},
  year={2024},
  publisher={APS}
}

@article{xu_analysis_1994,
  title = {An analysis of non-planar crack growth under mixed mode loading},
  author = {Xu, G. and Bower, A. F. and Ortiz, M.},
  journal = {International Journal of Solids and Structures},
  volume = {31},
  number = {16},
  pages = {2167--2193},
  year = {1994},
  doi = {10.1016/0020-7683(94)90205-4}
}

@article{lin_criterion_2010,
    title = {Criterion for initiation of cracks under mixed-mode {I} + {III} loading},
    volume = {165},
    issn = {0376-9429, 1573-2673},
    url = {http://link.springer.com/10.1007/s10704-010-9476-7},
    doi = {10.1007/s10704-010-9476-7},
    number = {2},
    urldate = {2023-09-05},
    journal = {International Journal of Fracture},
    author = {Lin, Bisen and Mear, M. E. and Ravi-Chandar, K.},
    month = oct,
    year = {2010},
    pages = {175--188},
}

@article{trejo_elasticity_2013,
	title = {Elasticity and wrinkled morphology of \textit{{Bacillus} subtilis} pellicles},
	volume = {110},
	issn = {0027-8424, 1091-6490},
doi = {10.1073/pnas.1217178110},
	number = {6},
	urldate = {2025-06-27},
	journal = {Proceedings of the National Academy of Sciences},
	author = {Trejo, Miguel and Douarche, Carine and Bailleux, Virginie and Poulard, Christophe and Mariot, Sandrine and Regeard, Christophe and Raspaud, Eric},
	month = feb,
	year = {2013},
	pages = {2011--2016},
}

@article{hartmann_emergence_2019,
	title = {Emergence of three-dimensional order and structure in growing biofilms},
	volume = {15},
	issn = {1745-2473, 1745-2481},
doi = {10.1038/s41567-018-0356-9},
	number = {3},
	urldate = {2025-07-14},
	journal = {Nature Physics},
	author = {Hartmann, Raimo and Singh, Praveen K. and Pearce, Philip and Mok, Rachel and Song, Boya and Díaz-Pascual, Francisco and Dunkel, Jörn and Drescher, Knut},
	month = mar,
	year = {2019},
	pages = {251--256},
}

@article{duclos_topological_2020,
	title = {Topological structure and dynamics of three-dimensional active nematics},
	volume = {367},
	issn = {0036-8075, 1095-9203},
doi = {10.1126/science.aaz4547},
	number = {6482},
	urldate = {2025-07-14},
	journal = {Science},
	author = {Duclos, Guillaume and Adkins, Raymond and Banerjee, Debarghya and Peterson, Matthew S. E. and Varghese, Minu and Kolvin, Itamar and Baskaran, Arvind and Pelcovits, Robert A. and Powers, Thomas R. and Baskaran, Aparna and Toschi, Federico and Hagan, Michael F. and Streichan, Sebastian J. and Vitelli, Vincenzo and Beller, Daniel A. and Dogic, Zvonimir},
	month = mar,
	year = {2020},
	pages = {1120--1124},
}

@article{fei_nonuniform_2020,
	title = {Nonuniform growth and surface friction determine bacterial biofilm morphology on soft substrates},
	volume = {117},
	issn = {0027-8424, 1091-6490},
doi = {10.1073/pnas.1919607117},
	number = {14},
	urldate = {2025-06-27},
	journal = {Proceedings of the National Academy of Sciences},
	author = {Fei, Chenyi and Mao, Sheng and Yan, Jing and Alert, Ricard and Stone, Howard A. and Bassler, Bonnie L. and Wingreen, Ned S. and Košmrlj, Andrej},
	month = apr,
	year = {2020},
	pages = {7622--7632},
}

@article{ahrens2013whole,
  title={Whole-brain functional imaging at cellular resolution using light-sheet microscopy},
  author={Ahrens, Misha B and Orger, Michael B and Robson, Drew N and Li, Jennifer M and Keller, Philipp J},
  journal={Nature methods},
  volume={10},
  number={5},
  pages={413--420},
  year={2013},
  publisher={Nature Publishing Group}
}

@article{chen2014lattice,
  title={Lattice light-sheet microscopy: imaging molecules to embryos at high spatiotemporal resolution},
  author={Chen, Bi-Chang and Legant, Wesley R and Wang, Kai and Shao, Lin and Milkie, Daniel E and Davidson, Michael W and Janetopoulos, Chris and Wu, Xufeng S and Hammer III, John A and Liu, Zhe and others},
  journal={Science},
  volume={346},
  number={6208},
  pages={1257998},
  year={2014},
  publisher={American Association for the Advancement of Science}
}

@article{huisken2004optical,
  title={Optical sectioning deep inside live embryos by selective plane illumination microscopy},
  author={Huisken, Jan and Swoger, Jim and Del Bene, Filippo and Wittbrodt, Joachim and Stelzer, Ernst HK},
  journal={Science},
  volume={305},
  number={5686},
  pages={1007--1009},
  year={2004},
  publisher={American Association for the Advancement of Science}
}

@article{stelzer2015light,
  title={Light-sheet fluorescence microscopy for quantitative biology},
  author={Stelzer, Ernst HK},
  journal={Nature methods},
  volume={12},
  number={1},
  pages={23--26},
  year={2015},
  publisher={Nature Publishing Group US New York}
}

@article{wei2026falling,
  title={Falling through the cracks: energy storage along segmented brittle crack fronts},
  author={Wei, Xinyue and Kolinski, John M},
  journal={Physical Review Letters},
  volume={136},
  number={19},
  pages={198201},
  year={2026},
  publisher={APS}
}

@article{li2026following,
  title={Following the thread: surface and bulk solvent migration in silicone elastomers from local volumetric swelling},
  author={Li, Chenzhuo and Beyeler, Tom and Chalhoub, Marc Antonio and Kolinski, John M},
  journal={arXiv preprint arXiv:2605.12125},
  year={2026}
}

@article{withers2021x,
  title={X-ray computed tomography},
  author={Withers, Philip J and Bouman, Charles and Carmignato, Simone and Cnudde, Veerle and Grimaldi, David and Hagen, Charlotte K and Maire, Eric and Manley, Marena and Du Plessis, Anton and Stock, Stuart R},
  journal={Nature Reviews Methods Primers},
  volume={1},
  number={1},
  pages={18},
  year={2021},
  publisher={Nature Publishing Group UK London}
}

@book{cheng2016poroelasticity,
  title={Poroelasticity},
  author={Cheng, Alexander H-D},
  volume={27},
  year={2016},
  publisher={Springer}
}

@article{nie2009dynamic,
  title={Dynamic tensile testing of soft materials},
  author={Nie, Xu and Song, Bo and Ge, Yun and Chen, WW and Weerasooriya, Tusit},
  journal={Experimental mechanics},
  volume={49},
  number={4},
  pages={451--458},
  year={2009},
  publisher={Springer}
}

@article{harding1960tensile,
  title={Tensile testing of materials at impact rates of strain},
  author={Harding, JWEOC and Wood, EO and Campbell, JD},
  journal={Journal of mechanical engineering science},
  volume={2},
  number={2},
  pages={88--96},
  year={1960},
  publisher={SAGE Publications Sage UK: London, England}
}

@article{catheline2004measurement,
  title={Measurement of viscoelastic properties of homogeneous soft solid using transient elastography: An inverse problem approach},
  author={Catheline, Stefan and Gennisson, J-L and Delon, Giles and Fink, Mathias and Sinkus, Ralph and Abouelkaram, Sa{\i}d and Culioli, Joseph},
  journal={The Journal of the Acoustical Society of America},
  volume={116},
  number={6},
  pages={3734--3741},
  year={2004},
  publisher={Acoustical Society of America}
}

@article{nitta2021review,
  title={A review of physical and engineering factors potentially affecting shear wave elastography},
  author={Nitta, Naotaka and Yamakawa, Makoto and Hachiya, Hiroyuki and Shiina, Tsuyoshi},
  journal={Journal of Medical Ultrasonics},
  volume={48},
  number={4},
  pages={403--414},
  year={2021},
  publisher={Springer}
}

@article{van2020propagation,
  title={Propagation and attenuation of mechanical signals in ultrasoft 2D solids},
  author={van Doorn, Jan Maarten and Higler, Ruben and Wegh, Ronald and Fokkink, Remco and Zaccone, Alessio and Sprakel, Joris and van der Gucht, Jasper},
  journal={Science Advances},
  volume={6},
  number={37},
  pages={eaba6601},
  year={2020},
  publisher={American Association for the Advancement of Science}
}

@article{lu2000deformation,
  title={Deformation measurements by digital image correlation: Implementation of a second-order displacement gradient},
  author={Lu, H and Cary, PD},
  journal={Experimental mechanics},
  volume={40},
  number={4},
  pages={393--400},
  year={2000},
  publisher={Springer}
}

@article{pierron2011performances,
  title={Performances and limitations of three ultra high-speed imaging cameras for full-field deformation measurements},
  author={Pierron, Fabrice and Cheriguene, Rachid and Forquin, Pascal and Moulart, Raphael and Rossi, Marco and Sutton, MA},
  journal={Applied Mechanics and Materials},
  volume={70},
  pages={81--86},
  year={2011},
  publisher={Trans Tech Publ}
}
\end{document}